\documentclass[aps,pre,twocolumn,nofootinbib,superscriptaddress]{revtex4-2}
\usepackage[T1]{fontenc}
\usepackage[utf8]{inputenc}
\usepackage{amsmath,amssymb,amsthm,mathtools}
\usepackage{bm}
\usepackage{dcolumn}
\usepackage{graphicx}
\usepackage{array}
\usepackage{makecell}
\usepackage{capt-of}
\usepackage[colorlinks=true,linkcolor=blue,citecolor=blue,urlcolor=blue]{hyperref}
\newtheorem{namedthm}{Theorem}
\newenvironment{lthm}[1]{\renewcommand\thenamedthm{#1}\namedthm}{\endnamedthm}
\newtheorem{lemma}{Lemma}
\newtheorem{proposition}{Proposition}
\newtheorem{corollary}{Corollary}
\newtheorem{conjecture}{Conjecture}
\theoremstyle{remark}\newtheorem{remark}{Remark}
\theoremstyle{definition}
\newcommand{\Pex}{P_{\rm ex}}
\newcommand{\eps}{\varepsilon}

\begin{document}

\makeatletter
\renewenvironment{widetext}{%
  \par\ignorespaces
  \onecolumngrid
}{%
  \par
  \twocolumngrid\global\@ignoretrue
  \@endpetrue
}%
\makeatother

\title{The Energetic Cost of Kinetic Discrimination}

\author{Rohit Ravi}
\affiliation{Center for Data Science, Courant Institute of Mathematical Sciences, New York University, New York, New York 10011, USA}

\begin{abstract}
We consider kinetic discrimination in the class of Wong, Amir and Gunawardena (WAG) [Phys.\ Rev.\ E \textbf{98}, 012420 (2018)], in which an incorrect substrate differs from the correct one only by a common factor $a>1$ on its unbinding rates. For three mechanisms sampled at $a=e^{20}$, WAG observed that lowering the error $\eps$ below $\eps_0=1/a$ costs $\sigma\ln(\eps_0/\eps)<P$, where $\sigma$ is the product flux and $P$ the entropy production rate, and suggested that this holds for every network of the class. We prove it for every network of the class and every $a>1$, in the form $P/\sigma\ge E+E^2/[2(a-1)]$ with $E=\ln(\eps_0/\eps)$, also per net product. The bound charges only the entropy production of the correct substrate's binding and unbinding transitions. Near equilibrium the total dissipation per unit of $E$ is at least $\kappa_D=4(a^2+1)/[a(a-1)]$, and its least value as $E\to0$ is at most a two-site constant $\kappa_2(a)$, which is optimal over all topologies in linear response; $\kappa_2/\kappa_D\to4$ as $a\to1$. With internal barrier factors in $[1/a,a]$ both the bound $4a/(a-1)$ on the correct branch and the bound $P/\sigma\ge\kappa_D(1-e^{-E})$ on the total dissipation survive, and the least total dissipation per unit of $E$ as $E\to0$ is confined to $[\kappa_D,\kappa_{\rm s}(a)]$ for a two-site constant $\kappa_{\rm s}$, with $\kappa_{\rm s}/\kappa_D\to1$ as $a\to1$ and $\kappa_{\rm s}-\kappa_D=O(1/a)$ as $a\to\infty$, whereas $\kappa_2-\kappa_D$ is of order $a^{-1/2}$. For step-specific factors, as in real enzymes, the same certificates give a bound with an explicit prefactor, measured from a zero-drive reference error that reduces to $\eps_0$ in the class; exact counterexamples show that no such bound survives once the catalytic factor exceeds the exit's unbinding factor. For published ribosome and T7 DNA polymerase models this bound is satisfied but trivial or very weak.
\end{abstract}

\maketitle

\section{Introduction}

Kinetic proofreading~\cite{Hopfield1974,Ninio1975} lowers the error of molecular discrimination below its equilibrium value by spending free energy~\cite{Boeger2022}. Error--dissipation trade-offs have been derived or mapped for specific schemes by Bennett~\cite{Bennett1979}, by Ehrenberg and Blomberg~\cite{EhrenbergBlomberg1980}, and by Kolomeisky, Igoshin and co-workers~\cite{YKI2022,MKI2019}. Other work relates speed, error and dissipation in proofreading chains and classifies the discrimination regimes that a network topology allows~\cite{MuruganHuseLeibler2012,MuruganHuseLeibler2014}, or bounds the cost per wrong incorporation in copying and templating~\cite{SartoriPigolotti2015,PigolottiSartori2016,OuldridgeTenWolde2017}. We answer a question posed by Wong, Amir and Gunawardena (WAG)~\cite{WAG2018}.

WAG treated networks of arbitrary complexity. In the class of their Sec.~VIII [their Eqs.~(19)--(20); section, equation and figure numbers as in the published article], the correct and incorrect substrates bind at the same rates, the incorrect substrate's return edges to the empty state are faster by a factor $x$, and every other label is shared. For the broader class of dissociation-based mechanisms [their Eq.~(8)] whose error falls faster than $1/x$, WAG proved the asymptotic relation $\sigma\ln(\eps^{-1})\precsim P$ as $x\to\infty$, outside a parameter set of measure zero [their Eq.~(17) and Appendix~B]. At finite parameter values they sampled the labels of three mechanisms in the class (the Hopfield scheme, a T-cell-receptor scheme and one further scheme) at $x=e^{20}$. From these samples they inferred the bound
\begin{equation}
\sigma\ln(\eps_0/\eps)<P\qquad(\eps<\eps_0)
\label{eq:wag21}
\end{equation}
[their Eq.~(21)] ``for finite parameter values'', and they wrote: ``It is possible that Eq.~(21) holds for any discrimination-based mechanism whose edge labels satisfy Eqs.~(19) and (20).'' We prove this for every network of the class [hypotheses (H1)--(H3) of Sec.~\ref{sec:model}] and every $a>1$, in the form $P/\sigma\ge E+E^2/[2(a-1)]$ (Corollary~\ref{cor:wag}). Relative to WAG's Eq.~(17), what is new is a non-asymptotic statement for the narrower class of their Eqs.~(19)--(20): it holds at every finite discrimination factor and for every choice of labels, with constant $1$ and the explicit term $E^2/[2(a-1)]$, which matters for weak discrimination and is about $10^{-9}E^2$ at $x=e^{20}$, and its near-equilibrium constants are sharp for the binding and unbinding dissipation (Sec.~\ref{sec:refine}). Eq.~(17) bounds the larger excess $\ln(1/\eps)=E+\ln a$, but only up to an unspecified constant and as $x\to\infty$; neither statement implies the other.

Real proofreading enzymes also discriminate kinetically, but in fitted models of the ribosome and of T7 DNA polymerase the incorrect substrate's rates differ from the correct one's by step-specific factors~\cite{BKI2017}. Section~\ref{sec:stepspecific} extends the certificates to such factors (Theorem~\ref{thm:G}): the bound holds with an explicit prefactor, and the excess is measured from a reference fixed by the factors. For an incorrect branch that differs by a common energy shift of the bound states, a uniform barrier factor and a catalytic factor $\omega$, this reference is the zero-drive error $\eps_{\rm b}=\omega\gamma_n/a_n$: the product-flux ratio when every bound state is in equilibrium with the free substrates. Inside the class it is WAG's $\eps_0$. Exact counterexamples show which hypotheses cannot be dropped. An exact two-site example shows that the error defined by net product currents can stay below $\eps_{\rm b}$ at vanishing dissipation per net product even when $\omega$ is below the exit's unbinding factor. For the published ribosome and T7 DNA polymerase models the extended bound is satisfied but trivial or very weak, and whether T7 beats $\eps_{\rm b}$ at all depends on a poorly constrained unbinding factor. Energetic discrimination, in which shifted bound-state energies lower the equilibrium error itself at no cost~\cite{SartoriPigolotti2013}, is not charged by these bounds, because the excess is measured from the shifted reference.

The proof uses only the entropy production of the edges through which the correct substrate binds and unbinds; internal driving, proofreading cycles and the incorrect branch are not needed. Heuristically, $E>0$ requires an imbalance between binding and unbinding at the exit sites, which dissipates; Proposition~\ref{prop:master} turns this into an inequality. Entropy is measured in units of $k_B$, so $P/\sigma$ and every constant $\kappa$ below are dimensionless: $k_BT\,P/\sigma$ is the heat dissipated per correct product. Corollary~\ref{cor:wag} says that each factor $e$ of error reduction below $\eps_0$ costs at least $k_BT$ per correct product. Near equilibrium the total cost per unit of $E$ is at least $\kappa_D=4(a^2+1)/[a(a-1)]$ (Theorem~\ref{thm:D}), which is $7.2\,k_BT$ at $\Delta=\ln a=1$ and, like the other near-equilibrium constants below, diverges as $(a-1)^{-1}$. Explicit two-site networks reach the small-$E$ slope $\kappa_2(a)$ (Table~\ref{tab:total}). Within linear response no topology does better (Theorem~\ref{thm:R}); whether networks outside that regime can is open (Conjecture~\ref{conj:lr}). As $a\to1$, $\kappa_2/\kappa_D\to4$. With internal barrier factors in $[1/a,a]$, $\kappa_D$ still bounds the total cost (Theorem~\ref{thm:M}), and two-site networks with barrier factor $1/a$ reach the small-$E$ slope $\kappa_{\rm s}(a)$ (Theorem~\ref{thm:R}), so the least cost per unit of $E$ as $E\to0$ lies in $[\kappa_D,\kappa_{\rm s}]$. The ratio $\kappa_{\rm s}/\kappa_D$ tends to $1$ as $a\to1$ and is at most $1.027$ at the values we computed; as $a\to\infty$, $\kappa_{\rm s}-\kappa_D=O(1/a)$, whereas $\kappa_2-\kappa_D$ is of order $a^{-1/2}$. Sec.~\ref{sec:numerics} measures how far the Hopfield scheme lies above the bound.

Section~\ref{sec:model} defines the class and the reduction $P\ge\Pex$, Sec.~\ref{sec:short} proves the bound, Secs.~\ref{sec:refine}--\ref{sec:numerics} refine and test it, and Sec.~\ref{sec:scope} treats selective barriers, step-specific factors and the networks outside both. Theorem~\ref{thm:B} is computer-assisted. Derivations and their symbolic checks are in the Supplemental Material~\cite{SM}.

\section{Class, entropy production and reduction}\label{sec:model}

\subsection{WAG's class}
\begin{figure}[tbp]
\includegraphics[width=\columnwidth]{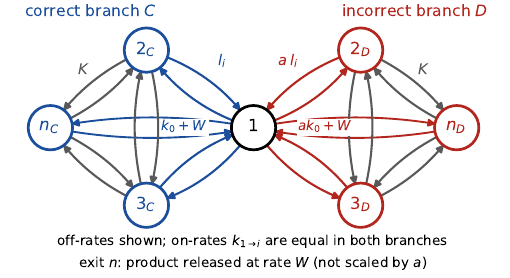}
\caption{WAG's butterfly class. The correct branch $C$ (left) and incorrect branch $D$ (right) share the empty vertex~$1$ and have identical internal graphs and labels $K$ (grey). Binding rates $k_{1\to i}$ are equal in both branches; every unbinding rate is larger by the factor $a$ on the incorrect side, except the product-release rate $W$, which is included additively in the return label of the exit state $n$ and is not scaled. Each binding/unbinding pair is labelled by its unbinding rate; the exit pair carries $k_0+W$ (correct) and $ak_0+W$ (incorrect). Only three bound states are drawn; the results hold for any number and any internal topology.}
\label{fig:schematic}
\end{figure}

We call WAG's graph $G=G_C\oplus_1G_D$ a \emph{butterfly}~\cite{WAG2018}: two structurally identical branches share the empty vertex~$1$ (Fig.~\ref{fig:schematic}). All edges are structurally reversible.

We follow WAG's notation with two changes. Our discrimination factor $a=e^\Delta$ is WAG's $x$, and our exit unbinding rate $k_0$ is WAG's exit constant, which WAG call $a$; the letter $a$ therefore means different things in the two papers. We write $k_{i\to j}$ for the label (rate) of the edge $i\to j$. The class is the one of WAG's Sec.~VIII, Eqs.~(19)--(20); WAG's broader dissociation-based class [their Eq.~(8)], for which they prove the asymptotic relation (17), is a condition on degrees in $x$ and is not used here. Symbols are collected in Table~\ref{tab:notation} (Appendix~\ref{app:notation}).

\paragraph{Hypotheses.} A network belongs to the class if
\begin{itemize}
\item[(H1)] on-rates are equal, $k_{1\to i_C}=k_{1\to i_D}$;
\item[(H2)] every return edge of the incorrect branch is faster by a common factor $a>1$: $k_{i_D\to1}=a\,k_{i_C\to1}$ for $i\neq n$, and at the exit vertex $n$, $k_{n_C\to1}=k_0+W$ and $k_{n_D\to1}=ak_0+W$;
\item[(H3)] internal labels are equal in the two branches, and the product-release rate $W$ is not scaled.
\end{itemize}
These are WAG's Eqs.~(19)--(20). As in WAG, the graph is strongly connected, every edge is structurally reversible, and all labels are positive. Every result below assumes (H1)--(H3) unless it states otherwise; Sec.~\ref{sec:selective} relaxes (H3). All three hypotheses enter Lemma~\ref{lem:id} through identity (TT); we do not claim that any of them is necessary.

\paragraph{WAG's observables.} The speed is $\sigma=W\pi(n_C)$, the one-way product flux, and the error fraction is $\eps=\pi(n_D)/\pi(n_C)$; because $W$ is not scaled, this is also the ratio $W\pi(n_D)/W\pi(n_C)$ of incorrect to correct product fluxes. Its reference $\eps_0$ is, in WAG's definition, the equilibrium error of the closed system ($W=0$); in the class it equals $1/a$. For $W>0$ a network of the class is generally not at equilibrium. When it is, for example with an exit state joined only to vertex~$1$ and all cycles balanced, its error is
\[
\eps=\frac{k_0+W}{ak_0+W}>\frac1a,
\]
so the reference $1/a$ is not the equilibrium error of the operating network. Inside the class only the reference $1/a$ is used; Sec.~\ref{sec:ooc} treats the difference outside it. The dissipation $P$ is the total Schnakenberg entropy production rate~\cite{Schnakenberg1976} over all edge pairs, with the product-generation rate $W$ included additively in the return label as above.

\subsection{Two-copy form}
Let $\rho_1$ be the stationary probability of vertex~$1$, and put $r_i=k_{1\to i}\rho_1$. Write $p_i=\pi(i_C)$ and $q_i=\pi(i_D)$ for the bound states $i$. The branch balances then read
\begin{align}
r_i+\textstyle\sum_jK_{ji}p_j&=(l_i+w_i+\textstyle\sum_jK_{ij})\,p_i, \label{eq:R}\\
r_i+\textstyle\sum_jK_{ji}q_j&=(a\,l_i+w_i+\textstyle\sum_jK_{ij})\,q_i. \label{eq:W}
\end{align}
Here $l_i=k_{i_C\to1}$ for $i\ne n$ and $l_n=k_0$; $w_n=W$ and $w_i=0$ otherwise; $K_{ij}$ are the internal labels; and $r_i=0$ for states not adjacent to vertex~$1$. The balance at vertex~$1$ is implied by the branch balances.

We allow several exit states ($w_i>0$ for several $i$). Write $b=a-1$, $c=4a/b$, $u_i=aq_i/p_i$, $U_i=l_ip_i$, $J_i=w_ip_i$, $X_i=U_i+J_i$, $f_{ji}=K_{ji}p_j$ and $J=\sum_iJ_i=\sigma$. Define $E$ by
\[
e^{-E}=\sum_i\frac{J_i}{J}u_i=\frac{aJ_W}{J},\qquad J_W=\sum_iw_iq_i .
\]
For a single exit, $e^{-E}=\eps/\eps_0$, so $E=\ln(\eps_0/\eps)$.

\paragraph{Exchange entropy production.} Let $T(x,y)=(y-x)\ln(y/x)$, with $T(0,0):=0$. The binding/unbinding (``exchange'') entropy production of the correct branch is
\[
\Pex=\sum_iT(X_i,r_i).
\]
This is exactly the sum of the Schnakenberg terms of the edge pairs $1\rightleftarrows i_C$, because WAG lump $W$ into the return label.

\paragraph{The lumped product edge.} WAG's $P$ treats product release as one more unbinding channel, whose reverse (product rebinding) is contained in the injection $r_n$. This is the standard Schnakenberg entropy production of their Markov chain, and it is the quantity bounded here.

Resolve the injection into substrate binding and product rebinding, $r_i=r_i^s+r_i^p$ with $0\le r_i^p\le r_i$. This splits one edge pair into two parallel channels with the same total rates, so the Markov chain and its stationary state are unchanged, and the resolved entropy production is never smaller: $T(U_i,r^s_i)+T(J_i,r^p_i)\ge T(X_i,r_i)$ by the subadditivity of the perspective function $T$. Every lower bound below therefore also holds for the resolved form. If product release is made irreversible ($r^p_i=0<J_i$), the Schnakenberg $P$ is infinite and the bound is trivial.

The split is fixed physically by the product's chemical potential, which WAG's chain leaves unspecified: the fraction of release that rebinds is $\theta=e^{-A_p}$, with $A_p$ the affinity of product release, so $r_n^p=\theta J_n$. This split is admissible when $\theta J_n\le r_n$; for larger $\theta$ the specified chemical potential defines a different chain. The physical observable is then the resolved entropy production $P_{\rm res}\ge P$ per net product, where the net product flux is $\sigma_{\rm net}=(1-\theta)\sigma\le\sigma$. Because $P_{\rm res}/\sigma_{\rm net}\ge P/\sigma$, every lower bound on $P/\sigma$ in this paper is also a lower bound on the heat per net correct product, for every admissible product chemical potential.

Similarly, $\Pex^D=\sum_iT(X^D_i,r_i)$ with $X^D_i=(al_i+w_i)q_i$ is the exchange entropy production of the incorrect branch. Every Schnakenberg term is nonnegative, so
\begin{equation}
P=\Pex+\Pex^D+P_{\rm int}^C+P_{\rm int}^D\ \ge\ \Pex+\Pex^D\ \ge\ \Pex .
\label{eq:Pdom}
\end{equation}
Strong connectivity gives $p_i,q_i>0$. Structural reversibility gives $r_i>0$ whenever $X_i>0$, and conversely. Sites with $r_i=X_i=0$ contribute zero to every sum below.

\section{Proof of the WAG inequality}\label{sec:short}

\begin{lemma}[Exact identities]\label{lem:id}
For every network of the class (H1)--(H3) and every bound state $i$:
\begin{align*}
&\textstyle\sum_j(f_{ij}-f_{ji})=r_i-X_i, \tag{KL}\\
&bU_i=r_i\Bigl(\frac{a}{u_i}-1\Bigr)+\sum_jf_{ji}\Bigl(\frac{u_j}{u_i}-1\Bigr). \tag{TT}
\end{align*}
\end{lemma}
\begin{proof}
(KL) is Eq.~\eqref{eq:R}, Kirchhoff's law at $i_C$. For (TT), multiply Eq.~\eqref{eq:W} by $a$, substitute $q_j=u_jp_j/a$ and divide by $u_i$. This gives $ar_i/u_i+\sum_jf_{ji}u_j/u_i=aU_i+J_i+\sum_jf_{ij}$. Subtracting Eq.~\eqref{eq:R} gives (TT).
\end{proof}

Let $f(s)=(s-1)\ln s$, so that $T(x,y)=yf(x/y)$. Let $f^*(\alpha)=\sup_{s>0}[\alpha s-f(s)]$ be its convex conjugate. It is finite and increasing, with $f^*(0)=0$, and
\[
f^*(\alpha)=\varpi+1/\varpi+\alpha-2,\qquad \varpi e^{\varpi}=e^{1-\alpha}
\]
($\varpi$ is the principal branch of the Lambert function). Parametrically, $f^*(\hat\alpha(t))=\hat f(t)$ with $\hat\alpha(t)=\ln t+1-1/t$ and $\hat f(t)=t-1+\ln t$.

\begin{proposition}[Certificate identity]\label{prop:master}
For arbitrary numbers $F_i,H_i$, put
\begin{align*}
\alpha_i&=F_i+H_i/b,\\
R_i&=[F_i(a/u_i-1)+H_i]/b,\\
C_{ji}&=[F_i(u_j/u_i-1)-(H_j-H_i)]/b.
\end{align*}
Then
\begin{multline}
\Pex-\sum_iJ_iF_i=\sum_i\bigl[T(X_i,r_i)-\alpha_iX_i+f^*(\alpha_i)r_i\bigr]\\
+\sum_ir_i\bigl[R_i-f^*(\alpha_i)\bigr]+\sum_{j\to i}f_{ji}C_{ji}. \label{eq:master}
\end{multline}
Now suppose $F_i=F(u_i)$ and $H_i=H(u_i)$, where
\begin{itemize}
\item[] \textup{(PAIR)} $H$ is concave on $(0,\infty)$ with $F(u)/u\in\partial H(u)$ (the superdifferential), and
\item[] \textup{(DUAL)} $f^*(F+H/b)\le[F(a/u-1)+H]/b$ for all $u>0$.
\end{itemize}
Then $\Pex\ge\sum_iJ_iF(u_i)$.
\end{proposition}
\begin{proof}
Multiply (TT) by $F_i/b$ and sum over $i$. Multiply (KL) by $H_i/b$ and sum, using $X_i=r_i-\sum_j(f_{ij}-f_{ji})$. Adding the two sums gives
\[
\sum_i\alpha_iX_i=\sum_iJ_iF_i+\sum_ir_iR_i+\sum_{j\to i}f_{ji}C_{ji},
\]
which is Eq.~\eqref{eq:master} after subtraction from $\Pex$; the $f^*$ terms cancel.

On the right-hand side, (i) each first bracket equals $r_i[f(s_i)-\alpha_is_i+f^*(\alpha_i)]\ge0$, with $s_i=X_i/r_i$, by Fenchel--Young, and it vanishes if $r_i=X_i=0$; (ii) the second sum is nonnegative by DUAL; and (iii) PAIR states $H(u_j)\le H(u_i)+(F(u_i)/u_i)(u_j-u_i)$, which is $C_{ji}\ge0$. No reversibility of internal edges is used.
\end{proof}
If moreover $F\ge0$ is convex with $F=0$ on $[1,\infty)$, Jensen's inequality with weights $J_i/J$ gives
\begin{equation}
\Pex\ge\sum_iJ_iF(u_i)\ge J\,F(e^{-E}).
\label{eq:jensen}
\end{equation}

\begin{lthm}{L}\label{thm:L}
For every network of the class (H1)--(H3) and any number of exits, with $\ell=(-\ln u)_+$ and $\ell_i=\ell(u_i)$:
\[
\Pex\ge\sum_iJ_i\Bigl[\ell_i+\frac{\ell_i^2}{2b}\Bigr]\ge J\Bigl[E+\frac{E^2}{2(a-1)}\Bigr]\qquad(E\ge0).
\]
\end{lthm}
\begin{proof}
Take $F=\ell+\ell^2/(2b)$ and $H=-[\ell^2/2+\ell^3/(6b)]$ on $(0,1)$, both zero on $[1,\infty)$.

\emph{PAIR.} $H'=F/u>0$ is decreasing in $u$ and vanishes at $u=1$.

\emph{DUAL.} Here $\alpha=\ell-\ell^3/(6b^2)$. It suffices to show $R-\alpha s+f(s)\ge0$ for all $s>0$. With $a=b+1$, the left side expands exactly as (verified symbolically; Supplemental Material~\cite{SM})
\begin{multline*}
\bigl[\ell e^\ell-\ell s+f(s)\bigr]+\tfrac1b\bigl[\tfrac{\ell^2}2(e^\ell-1)+\ell(e^\ell-1)\bigr]\\
+\tfrac1{b^2}\bigl[\tfrac{\ell^2}2(e^\ell-1)-\tfrac{\ell^3}6+\tfrac{s\ell^3}6\bigr].
\end{multline*}
The first bracket is nonnegative: if $s\le e^\ell$, then $\ell s\le\ell e^\ell$ and $f(s)\ge0$; if $s>e^\ell$, then $f(s)>(s-1)\ell$, so $\ell s-f(s)<\ell\le\ell e^\ell$. The second bracket is nonnegative, and the third is at least $\ell^3/3$ because $e^\ell-1\ge\ell$. Finally, $F$ is convex: it is a convex increasing function of the convex function $(-\ln u)_+$. Proposition~\ref{prop:master} and Eq.~\eqref{eq:jensen} then give the result.
\end{proof}

\begin{corollary}[WAG inequality]\label{cor:wag}
Every network of the class (H1)--(H3) with a single exit and $\eps<\eps_0$ satisfies
\[
\frac{P}{\sigma}\ \ge\ \frac{\Pex}{J}\ \ge\ E+\frac{E^2}{2(a-1)}\ >\ E=\ln\frac{\eps_0}{\eps}.
\]
With product rebinding resolved by any admissible split (Sec.~\ref{sec:model}), it also holds for the heat per net correct product, $P_{\rm res}/\sigma_{\rm net}$.
\end{corollary}
\begin{proof}
Combine Eq.~\eqref{eq:Pdom} with Theorem~\ref{thm:L}.
\end{proof}
\begin{remark}[Several exits]
If several bound states release product, every bound in this paper holds with $\sigma:=J$, the total correct-product flux, and $E:=\ln[J/(aJ_W)]$. In that case $\eps_0/\eps$ has no direct meaning in WAG's paper.
\end{remark}

\section{Refined bounds}\label{sec:refine}

\begin{lthm}{A}[sharp small-$E$ bound]\label{thm:A}
For every network of the class (H1)--(H3) and any number of exits, $\Pex\ge c\sum_iJ_i(1-u_i)_+\ge cJ(1-e^{-E})$, with $c=4a/(a-1)$.
\end{lthm}
\begin{proof}
Take $F=c(1-u)_+$ and $H=c(\ln u+1-u)\mathbf 1[u<1]$. PAIR holds because $H'=c(1/u-1)=F/u$ decreases to $0$ at $u=1$.

For DUAL with $u<1$, put $\zeta=1-u$, $\ell=-\ln u$ and $h=\ell-\zeta\ge0$. Then
\[
\alpha=c\,y,\quad y=\frac{a\zeta-\ell}{b},\qquad R=c\Bigl(y+\frac{a\zeta^2}{ub}\Bigr).
\]
(i) \emph{Hellinger step.} From $(s-1)\ln s\ge4(\sqrt s-1)^2$ we get $f^*(\alpha)\le4\alpha/(4-\alpha)$ for every $\alpha<4$. (ii) $\alpha$ is maximal at $u=1/a$, where it equals $c(1-\ln a/b)$; this is $<4$ because $\ln a>1-1/a$. (iii) \emph{Reduction.} Exactly,
\[
4\alpha-R(4-\alpha)=\frac{16a^2}{b^2u}\Phi,\qquad\Phi=uy^2+\frac ab\zeta^2y-\zeta^2 .
\]
(iv) \emph{Polynomial identity.}
\[
b^2\Phi=h(uh-\zeta^2)-b\zeta[h(1+u)-\zeta^2].
\]
(v) \emph{Signs.} $uh\le\zeta^2$ is equivalent to $\ln u\ge1-1/u$, and $(1+u)h\ge\zeta^2$ is equivalent to the log-mean inequality $\ln(1/u)\ge2(1-u)/(1+u)$. Hence $\Phi\le0$, and DUAL holds.
\end{proof}

\begin{remark}[Sharpness of Theorem~\ref{thm:A} as $E\to0$]\label{rem:Asharp}
The bound on $\Pex$ is approached within the class by a two-site network with all edges reversible (Table~\ref{tab:sharp}). A feeder $s$ has injection $r_s$, unbinding rate $l_s\to\infty$ and transfer rate $k_t=\tau l_s$ to the exit $n$, with back-rate $10^{-30}k_t$. The exit $n$ has unbinding rate $l_n=b/(a\delta)$, exit rate $1$ and injection $r_n=l_n+1-d$, and it receives the transfer flux $d=2+\delta/b$ from $s$. Then $1-u_n=\delta\,[1+O(\delta)]$ and
\[
\frac{\Pex}{cJ(1-e^{-E})}=1+\frac{\delta}{b}+O(\delta^2).
\]
The internal edge of this family has a large thermodynamic force, so its \emph{total} $P$ is far above the bound (Sec.~\ref{sec:total}).
\end{remark}

\begin{table}[tbp]
\caption{Asymptotic sharpness as $E\to0$, using the reversible two-site family ($l_s=10^{30}$, $\tau=10^{-20}$, back-rate $10^{-30}k_t$). Columns 2--3: $\Pex/[cJ(1-e^{-E})]$ (Theorem~\ref{thm:A}). Column 4: $\Pex^D/[\frac4{ab}J(1-e^{-E})]$ (Theorem~\ref{thm:D}) at $\delta=10^{-8}$.}
\label{tab:sharp}
\begin{ruledtabular}
\begin{tabular}{llll}
$\Delta$ & A, $\delta=10^{-4}$ & A, $\delta=10^{-8}$ & D, $\delta=10^{-8}$\\
\hline
0.3 & 1.000285954822 & 1.00000002858309 & 1.00000003858309\\
1 & 1.000058211464 & 1.000000005820083 & 1.000000015820083\\
3 & 1.000005243544 & 1.000000000524432 & 1.000000010524432\\
8 & 1.000000036895 & 1.000000000003856 & 1.000000010003856
\end{tabular}
\end{ruledtabular}
\end{table}

\begin{lthm}{W}[$a$-uniform]\label{thm:W}
Define $\mathcal K$ on $(0,1]$ parametrically for $t\ge1$ by
\[
\mathcal K=\hat\alpha(t),\qquad u=\hat\alpha(t)/\hat f(t),
\]
and set $\mathcal K=0$ on $[1,\infty)$. Then, for every network of the class (H1)--(H3) and any number of exits, $\Pex\ge\sum_iJ_i\mathcal K(u_i)\ge J\Psi(E)$ with $\Psi(E):=\mathcal K(e^{-E})$. Moreover, $\Psi(E)>E$ for $E>0$, $\Psi(E)=4E+O(E^2)$ as $E\to0$, and $\Psi(E)=E+\ln E+O(1)$ as $E\to\infty$.
\end{lthm}
\begin{proof}
$\mathcal K$ is the largest $F$ with $f^*(F)\le F/u$, because $f^*(k)/k$ is strictly increasing in $k>0$ ($f^*$ is strictly convex with $f^*(0)=0$, so its chord slope from the origin increases).

\emph{Monotonicity.} $du/dt=-\ln t\,(t^2-1)/(t^2\hat f^2)<0$, and
\[
\frac{d\mathcal K}{du}=-\frac{(t-1+\ln t)^2}{(t-1)\ln t}<0 .
\]
\emph{Convexity.}
\[
\frac{d}{dt}\frac{d\mathcal K}{du}=-\frac{(t-1-\ln t)(t-1+\ln t)(t\ln t-t+1)}{(\ln t)^2t(t-1)^2}<0,
\]
so $\mathcal K$ is convex. Since $\mathcal K'(1^-)=-4$, extending by zero keeps it convex.

\emph{PAIR.} Take $H=-\int_u^1\mathcal K(s)\,ds/s$. This is concave, since $\mathcal K/u$ decreases.

\emph{DUAL.} Since $H\le0$ and $f^*$ is increasing,
\[
f^*(\mathcal K+H/b)\le f^*(\mathcal K)=\mathcal K/u .
\]
On the other side, $[\mathcal K(a/u-1)+H]/b=\mathcal K/u+[\mathcal K(1/u-1)+H]/b$. The bracket is nonnegative because $-H\le \mathcal K\ln(1/u)\le \mathcal K(1/u-1)$.

\emph{$\Psi>E$.} The function $F=-\ln u$ satisfies $f^*(\ell)\le\ell e^\ell=\ell/u$ (first bracket in the proof of Theorem~\ref{thm:L}). By maximality, $\ell\le \mathcal K$ for $u<1$. The inequality is strict: for $\ell>0$ the supremum defining $f^*(\ell)$ is attained at a finite $s$, and the first-bracket argument is strict unless $s=e^\ell=1$, so $f^*(\ell)<\ell/u$. Hence $f^*(\ell)/\ell<1/u=f^*(\mathcal K)/\mathcal K$, and since $f^*(k)/k$ is strictly increasing, $\ell<\mathcal K$.
\end{proof}
Numerically, $\Psi(1)=2.7222704080$ and $\Psi(4)=6.9183866985$. Equivalently, $\Psi(E)=\inf_{\lambda>0}[1+\lambda(1-e^{-E})][E+\ln(1+1/\lambda)]$ (proof in the Supplemental Material~\cite{SM}).

\subsection{Total \texorpdfstring{$P$}{P}: the incorrect branch}\label{sec:total}
Equation~\eqref{eq:Pdom} leaves $\Pex^D$ unused. The incorrect branch obeys the same identity with the roles of the copies exchanged: $a\to a_D=1/a$, $b\to b_D=-b/a$ and $u\to u'=1/u$. Because $b_D<0$, PAIR becomes the condition that $H$ be \emph{convex} with $F/u'\in\partial H$. Explicitly: Proposition~\ref{prop:master} holds verbatim for $\Pex^D$ with $(a,b,u_i,J_i)\to(a_D,b_D,u'_i,J^D_i)$, $J^D_i=J_iu_i/a$; its Fenchel--Young sum uses $X^D_i$ and the same injections $r_i$, which is where (H1) enters.

\begin{lthm}{D}[mirrored certificate]\label{thm:D}
For every network of the class (H1)--(H3) and any number of exits, $\Pex^D\ge\frac{4}{ab}\sum_iJ_i(1-u_i)_+$. Consequently, for $E\ge0$,
\begin{multline*}
\frac{P}{\sigma}\ \ge\ \frac{\Pex+\Pex^D}{J}\ \ge\ \max\Bigl\{c(1-e^{-E}),\,\Psi(E),\,E+\tfrac{E^2}{2b}\Bigr\}\\
+\frac{4}{ab}(1-e^{-E}).
\end{multline*}
In particular, $P/\sigma\ge\kappa_D(1-e^{-E})$ with $\kappa_D:=\frac{4(a^2+1)}{a(a-1)}$.
\end{lthm}
\begin{proof}
Take $F=\frac4b(u'-1)_+$ and $H=\frac4b(u'-1-\ln u')\mathbf 1[u'>1]$, both functions of $u'$ and both zero for $u'\le1$.

\emph{PAIR.} $H$ is convex and $H'=F/u'$.

\emph{Product term.} Since $J^D_i=J_iu_i/a$, we get $J^D_iF(u'_i)=\frac4{ab}J_i(1-u_i)$ for $u_i<1$.

\emph{DUAL.} Put $z=u'-1$ and $\ell'=\ln u'$. Then
\[
\alpha=\frac4{b^2}(a\ell'-z),\qquad R=\frac4{b^2}\Bigl(a\ell'-\frac{z}{u'}\Bigr).
\]
(i) $\alpha$ is maximal at $u'=a$, where it equals $\frac4{b^2}(a\ln a-b)$; this is $<4$ because $\ln a<b$. (ii) Exactly, $4\alpha-R(4-\alpha)=\frac{16}{b^4u'}\Phi'$ with $\Phi'=u'(a\ell'-z)^2+z^2(a\ell'-z)-b^2z^2$. (iii) With $\xi=z-\ell'\ge0$,
\[
\Phi'=b^2(u'\ell'^2-z^2)+b\ell'(z^2-2u'\xi)+\xi(u'\xi-z^2).
\]
(iv) \emph{Signs}, for $u'>1$: $u'\ell'^2\le z^2$ because $\ln u'\le\sqrt{u'}-1/\sqrt{u'}$; $z^2\le2u'\xi$ because $\ln u'\le(u'-1/u')/2$; and $u'\xi\le z^2$ because $\ln u'\ge1-1/u'$. Hence $\Phi'\le0$, and DUAL follows by the Hellinger step.
The certificates for the two branches bound disjoint terms of Eq.~\eqref{eq:Pdom}, so the bounds add.
\end{proof}

\begin{remark}[Sharpness of Theorem~\ref{thm:D} for the exchange entropy production]\label{rem:Dsharp}
Take the family of Remark~\ref{rem:Asharp} and measure fluxes in units of the transfer flux $d$, so that the feeder delivers flux $1$ to the exit in the correct branch (rates are unchanged). The exit's injection is then $r_n=(l+1-d)/d=l/2+O(1)$, where $l=l_n=b/(a\delta)$ is its unbinding rate; this is the optimum derived in the Supplemental Material~\cite{SM}. The feeder has $u_s\to1$, so the incorrect branch delivers $1/a$ to the exit site. Hence
\begin{align*}
T(X^D_n,r_n)&=\frac1a\ln\Bigl(1+\frac{1}{ar_n}\Bigr)=\frac{2}{a^2l}\,[1+O(\delta)]\\
&=\frac{4}{ab}J(1-u_n)\,[1+O(\delta)],
\end{align*}
while the feeder's term vanishes as its rates diverge. So $\Pex^D/[\frac{4}{ab}J(1-e^{-E})]\to1$; the last column of Table~\ref{tab:sharp} gives $1+\delta(1+1/b)+O(\delta^2)$. Together with Remark~\ref{rem:Asharp}, the bound $\Pex+\Pex^D\ge\frac{4(a^2+1)}{a(a-1)}J(1-e^{-E})$ is approached as $E\to0$; as noted in Remark~\ref{rem:Asharp}, it is not approached for the total $P$.
\end{remark}

\subsection{Total \texorpdfstring{$P$}{P} in linear response}\label{sec:lr}
We first solve the problem in \emph{linear response}, for networks close to a detailed-balanced reference; whether the least dissipative networks of the class lie close to such a reference as $E\to0$ is the open part (Conjecture~\ref{conj:lr}). The reference is the closed system ($W=0$). There the incorrect branch is detailed-balanced too, since the factor $a$ cancels around every cycle through vertex~$1$, and $q_i=p_i/a$; for $W>0$ an equilibrium network instead has $q_n/p_n=(k_0+W)/(ak_0+W)$ (Sec.~\ref{sec:model}). Expanding every Schnakenberg term to second order about the reference turns the minimisation of $P/(\sigma E)$ into a finite quadratic programme in the edge currents, constrained by Kirchhoff's law in both branches. The Supplemental Material~\cite{SM} derives it: the reference state, the first-order currents of every edge in both branches, how the product flux enters, and the constraints.

For two bound states, a feeder $s$ joined to the exit $n$ by one internal edge, the programme can be solved in the limit of a large feeder conductance. Let $\nu_{\rm ex}$ and $\nu_{\rm in}$ be the equilibrium fluxes of the exit's binding/unbinding edge and of the internal edge, and let $j$ be the correct-branch current through the exit. At $\sigma=E=1$, the incorrect branch's Kirchhoff law at the exit fixes $j=(a\nu_{\rm ex}+b+\nu_{\rm in})/b$, and the small-$E$ slope of $P/(\sigma E)$ is
\begin{multline*}
\kappa_2(a)=\min_{\nu_{\rm ex},\nu_{\rm in}>0}\Bigl[\frac{j^2+(j+\nu_{\rm in})^2/a^2}{\nu_{\rm ex}}\\
+\frac{j^2+(j+\nu_{\rm in})^2/a}{\nu_{\rm in}}\Bigr],\quad j=\frac{a\nu_{\rm ex}+b+\nu_{\rm in}}{b}.
\end{multline*}
Selective barriers enter through $t=\lambda/a$. Let the incorrect branch's internal edge pairs carry symmetric barrier factors $\lambda_e$ as in Sec.~\ref{sec:selective} ($\lambda_e\equiv1$ in the class), and put $\tilde b=(a-1)/a$ and
\begin{multline*}
\kappa(a,t)=\min_{\nu_{\rm ex},\nu_{\rm in}>0}\Bigl[\frac{j^2+t^2(j+\nu_{\rm in})^2}{\nu_{\rm ex}}\\
+\frac{j^2+t(j+\nu_{\rm in})^2}{\nu_{\rm in}}\Bigr],\quad j=\frac{\nu_{\rm ex}+\tilde b+t\nu_{\rm in}}{1-t},
\end{multline*}
so that $\kappa_2(a)=\kappa(a,1/a)$; we write $\kappa_{\rm s}(a)=\kappa(a,1/a^2)$.
\begin{lthm}{R}[linear-response optimum]\label{thm:R}
Fix $a>1$, a single exit and $0<\lambda_0<a$. In the linear-response programme, the infimum of $P/(\sigma E)$ over all finite topologies, reference conductances and barrier factors $\lambda_e\in[\lambda_0,a]$ is $\kappa(a,\lambda_0/a)$. It is approached by two sites with $\lambda_e=\lambda_0$ as the feeder conductance diverges; in the class ($\lambda_0=1$, attained with $\lambda_e\equiv1$) it is $\kappa_2(a)$. Beyond linear response,
\[
\limsup_{E\to0}\,\inf_{\mathcal G^{\lambda_0}_a(E)}\frac{P}{\sigma E}\ \le\ \kappa(a,\lambda_0/a),
\]
where $\mathcal G^{\lambda_0}_a(E)$ is the set of single-exit networks with discrimination factor $a$ and excess $E$ that satisfy (H1) and (H2), have $W$ unscaled and carry symmetric internal barrier factors in $[\lambda_0,a]$. For $\lambda_0=1$ the networks that reach this bound lie in the class, so the same holds with $\kappa_2(a)$ for the set $\mathcal G_a(E)$ of single-exit networks of the class.
\end{lthm}
\begin{proof}[Proof sketch]
Normalise $\sigma=\zeta_n=1$, where $\zeta_i$ is the first-order difference of the relative occupation perturbations of the two branches, and let $d_e$ be its difference across the internal edge $e$. Multiplying both Kirchhoff laws by $\zeta_i$ and summing over sites shows that the exchange currents of the two branches have projections $-I$ and $-Q$ on $\zeta$, with $I=\sum_ej_ed_e$, $Q=\sum_ej^D_ed_e$, and $\sum_i\nu_i\zeta_i^2=I-Q-\tilde b$, where $\nu_i$ are the exchange conductances. By Cauchy--Schwarz the exchange dissipation is at least $\mathcal X(I,Q)=(I^2+Q^2)/(I-Q-\tilde b)$, which is convex. With $t_e=\lambda_e/a$ and internal conductance $\nu_e$, the incorrect internal current is $j^D_e=t_e(j_e+\nu_ed_e)$, and the edge's dissipation is $\nu_ed_e^2[v^2+t_e(v+1)^2]$ with $v=j_e/(\nu_ed_e)$. Let $(\mathcal A,\mathcal B)$ be minus the gradient of $\mathcal X$ at the two-site optimum. The inequality $v^2+t(v+1)^2\ge\mathcal Av+\mathcal Bt(v+1)$ is affine in $t$; it holds at $t=\lambda_0/a$ because the two-site internal cost is convex and 1-homogeneous and the optimum is stationary, and at $t=1$ because its minimum over $v$ is $(1-x+y)^2/2$, where $(x,y)$ are the optimal projections $(I,Q)$ divided by $I-Q-\tilde b$. Summing over edges and adding the supporting plane of $\mathcal X$ gives $P\ge\kappa(a,t_0)$ with $t_0=\lambda_0/a$. For each finite feeder conductance the two-site currents are realised by small rate perturbations of a network with all barrier factors equal to $\lambda_0$; at fixed conductances, $P/(\sigma E)$ along the perturbation tends to its second-order value, and $E$ covers every small positive value, which gives the bound on the $\limsup$. Details and a random-graph check are in the Supplemental Material~\cite{SM}.
\end{proof}
\begin{conjecture}\label{conj:lr}
Fix $a>1$. Then $\lim_{E\to0}\inf_{\mathcal G_a(E)}P/(\sigma E)=\kappa_2(a)$. By Theorem~\ref{thm:R}, this is equivalent to $\liminf_{E\to0}\inf_{\mathcal G_a(E)}P/(\sigma E)\ge\kappa_2(a)$.
\end{conjecture}
The conjecture asserts only that the cheapest networks at small $E$ are captured by linear response: no family in which some conductances vanish or diverge as $E\to0$ while local affinities stay finite can beat the quadratic programme. Theorem~\ref{thm:D} gives the lower bound in
\[
\kappa_D\ \le\ \liminf_{E\to0}\inf_{\mathcal G_a(E)}\frac{P}{\sigma E}\ \le\ \limsup_{E\to0}\inf_{\mathcal G_a(E)}\frac{P}{\sigma E}\ \le\ \kappa_2 .
\]
At the two-site optimum, $\nu_{\rm in}$ is a root of an explicit sextic, so $\kappa_2(a)$ is an algebraic function of $a$. The limits of $\kappa_D$ and $\kappa_2$ are proved (Supplemental Material~\cite{SM}): $\ln(a)\,\kappa_2(a)\to32$ and $\ln(a)\,\kappa_D(a)\to8$ as $a\to1$, so $\kappa_2/\kappa_D\to4$; and $\kappa_2(a)=4+4\sqrt5\,a^{-1/2}+O(a^{-1})$, $\kappa_D=4+4a^{-1}+O(a^{-2})$ as $a\to\infty$. Table~\ref{tab:total} lists values.

Explicit reversible butterflies built from the optimum reach $P/(\sigma E)=\kappa_2-O(E)$, computed exactly at $E=10^{-6}$ (Table~\ref{tab:total}). They lie slightly \emph{below} $\kappa_2E$, so $\kappa_2$ is a slope, not a finite-$E$ bound. The quadratic programme over graphs of three to five sites returns $\kappa_2$ to seven digits at $\Delta=0.3$, $1$, $3$ and $8$, as Theorem~\ref{thm:R} requires, and adversarial searches on the full nonlinear problem find no smaller slope (Supplemental Material~\cite{SM}).

If the conjecture holds, Theorem~\ref{thm:D} is not sharp for the total $P$ at finite $a$: $\kappa_2/\kappa_D$ is $3.90$, $3.15$, $1.61$ and $1.04$ at $\Delta=0.3$, $1$, $3$ and $8$. As $a\to\infty$ both constants tend to $4$, the small-$E$ constant of the $a$-independent Theorem~\ref{thm:W} ($\Psi(E)\approx4E$).

\section{Computer-assisted exponential bound}\label{sec:B}
The bounds above grow at most polynomially in $E$. The best certificate saturates DUAL; we call it $g$ (the solution of the saturated ODE of Appendix~\ref{app:ode}), and it grows like $u^{-1/b}=e^{E/b}$. We certify explicit piecewise-linear approximations to it.

\begin{lemma}[Checkable certificates]\label{lem:pl}
Let $0<u_0<\dots<u_N<1$ be rational, with slopes $\vartheta_0\ge\dots\ge \vartheta_{N-1}>0$. Define:
\begin{itemize}
\item $H(u_N)=0$, with $H$ affine of slope $\vartheta_k$ on $[u_k,u_{k+1}]$;
\item $F=\vartheta_ku$ on $[u_k,u_{k+1})$, and $F=H=0$ on $[u_N,\infty)$;
\item on $(0,u_0)$ the tail $F=\vartheta_0u_0(u_0/u)^{1/b}$, with $H=H(u_0)+b\,\vartheta_0u_0^{1+1/b}(u_0^{-1/b}-u^{-1/b})$.
\end{itemize}
Then PAIR holds. DUAL holds everywhere if it holds at both endpoints of every segment, each endpoint being evaluated with the slope of its own segment.
\end{lemma}
\begin{proof}
On a segment, $\alpha$ and $R$ are affine in $u$, and $f^*\circ\alpha$ is convex. On the tail, $\alpha$ is constant and $R$ increases as $u$ decreases. On $[u_N,\infty)$, $\alpha=R=0$.
\end{proof}

\paragraph{Rigorous checks.} An endpoint check $f^*(\alpha)\le R$ is certified by a rational $t$ with $\hat\alpha(t)\ge\alpha$ and $\hat f(t)\le R$, evaluated in ball arithmetic; the values $H(u_k)$ are exact rationals. For several exits, any affine $\Lambda\le F$ gives $\Pex/J\ge\Lambda(e^{-E})$ by Jensen's inequality applied to $\Lambda$; since $F=0$ on $[u_N,\infty)$, this requires $\Lambda$ to have nonpositive slope and $\Lambda(u_N)\le0$. The inequality $\Lambda\le F$ is verified exactly at the segment endpoints. On the tail $F$ is convex, so $F-\Lambda$ is smallest where the slope of $F$ equals that of $\Lambda$; that point is enclosed in ball arithmetic and checked there. Because the tail $F\propto u^{-1/b}$ covers all of $(0,u_0)$, the single-exit bound holds for every $E>0$ and grows like $e^{E/b}$. The bound for several exits is affine in $e^{-E}$ and therefore bounded.

\begin{figure*}[tbp]
\includegraphics[width=0.85\textwidth]{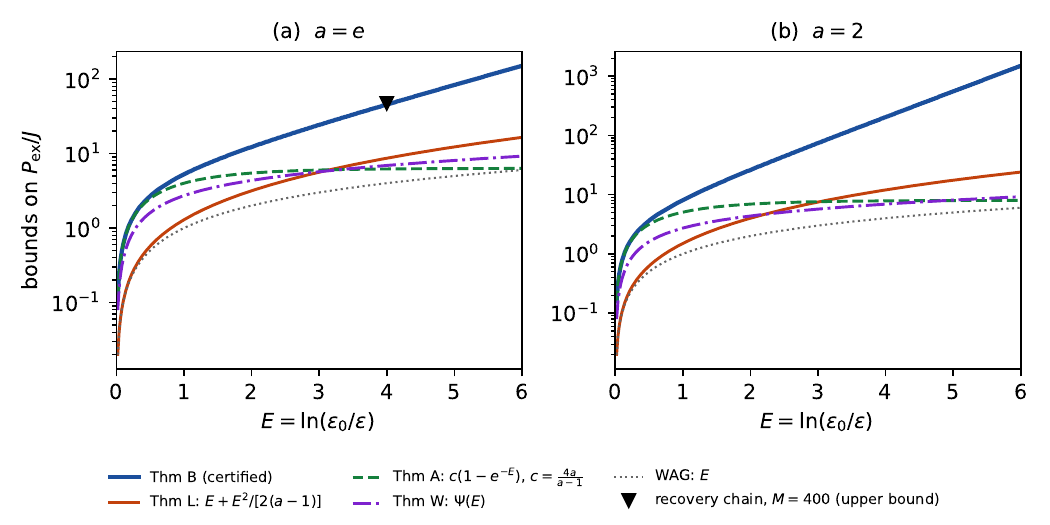}
\caption{Bounds on $\Pex/J$ for a single exit, where $J=\sigma$ is the correct-product flux, as functions of the excess discrimination $E$, at (a) $a=e$ and (b) $a=2$ (logarithmic vertical axis). The curves are lower bounds, and hence also lower bounds on $P/\sigma$. The triangle in (a) is not: it is the $M=400$ recovery chain at $E=4$ (Table~\ref{tab:chains}), an explicit network and hence an upper bound on $\inf\Pex/J$. Curves: the certified piecewise-linear certificate of Theorem~\ref{thm:B} (thick), Theorems~\ref{thm:L}, \ref{thm:A} and~\ref{thm:W}, and WAG's $E$. Each curve is drawn over the whole range; near $E=0$ the certificate of Theorem~\ref{thm:B} lies below Theorem~\ref{thm:A}, and the best bound is the upper envelope.}
\label{fig:bounds}
\end{figure*}

\begin{lthm}{B}[computer-assisted]\label{thm:B}
Let $a\in\{3/2,2,e,10\}$. For each of these $a$, the 3000-segment certificate of the archived release (\texttt{code/verifier/tables/thmB\_a\_*.json}) passes every endpoint check of Lemma~\ref{lem:pl} and every minorant check above, in exact rational and ball arithmetic (Arb, through python-flint). Hence, for every network of the class (H1)--(H3) and every $E>0$, $\Pex/J\ge\Upsilon_a(E)$, where $\Upsilon_a(E)$ is the value at $u=e^{-E}$ of the certificate $F$ for a single exit, and of an affine minorant $\Lambda\le F$ for any number of exits; Table~\ref{tab:B} lists values, and Fig.~\ref{fig:bounds} compares the bounds. Combined with Theorem~\ref{thm:A}, $\Pex/J\ge\max\{\Upsilon_a(E),\,c(1-e^{-E})\}$.
\end{lthm}

\begin{table}[tbp]
\caption{Certified lower bounds on $\Pex/J$ (lower ends of ball-arithmetic enclosures; the last two columns are rounded down at the printed digits). Near $E=0$ the discretised certificate is slightly weaker than Theorem~\ref{thm:A}: the $E=0.1$ rows show this at $a=e$, $a=2$ (any exits) and $a=10$, so the bound to use is the maximum. Because the certificate's $F$ jumps at the breakpoints, the single-exit values are pointwise in $E$, not a monotone envelope, and should not be interpolated between rows.}
\label{tab:B}
\begin{ruledtabular}
\begin{tabular}{llllll}
$a$ & $E$ & single exit & any exits & $c(1-e^{-E})$ & $\Psi(E)$\\
\hline
$e$ & 0.10 & 0.601888 & 0.599483 & 0.60217 & 0.3809\\
$e$ & 1.00 & 5.25064 & 5.23411 & 4.00000 & 2.7222\\
$e$ & 2.00 & 12.1911 & 12.1700 & 5.47151 & 4.3622\\
$e$ & 4.00 & 45.2886 & 45.1309 & 6.21200 & 6.9183\\
$e$ & 6.00 & 149.981 & 149.466 & 6.31222 & 9.2190\\
$2$ & 0.10 & 0.763352 & 0.760285 & 0.76130 & 0.3809\\
$2$ & 1.00 & 8.07507 & 8.04601 & 5.05696 & 2.7222\\
$2$ & 4.00 & 202.238 & 201.366 & 7.85347 & 6.9183\\
$3/2$ & 0.10 & 1.15800 & 1.15473 & 1.14195 & 0.3809\\
$3/2$ & 1.00 & 21.5499 & 21.4924 & 7.58544 & 2.7222\\
$3/2$ & 2.00 & 167.843 & 166.261 & 10.37597 & 4.3622\\
$10$ & 0.10 & 0.419573 & 0.419504 & 0.42294 & 0.3809\\
$10$ & 1.00 & 3.11149 & 3.08840 & 2.80942 & 2.7222\\
$10$ & 4.00 & 9.56603 & 9.55268 & 4.36304 & 6.9183\\
$10$ & 6.00 & 14.6409 & 14.6211 & 4.43342 & 9.2190\\
\end{tabular}
\end{ruledtabular}
\end{table}

\paragraph{Upper bounds on $\inf\Pex/J$.} A recovery-chain construction gives explicit upper bounds: a chain of $M+1$ sites with injections, unbinding edges, internal transfers and one exit, designed from the saturated ODE. At $a=e$, $E=4$ it gives $\Pex/J=48.107$ for $M=200$ and $47.1497$ for $M=400$, with $\Pex/(Jg)-1\approx8/M$ (Table~\ref{tab:chains}). Adding back-rates $10^{-12}$ times the forward rates puts the chains inside WAG's class and leaves $\Pex$ unchanged to 8 digits. Hence, for $\Pex$ on WAG's class at $a=e$ and $E=4$,
\[
45.28\le\inf_{\mathcal G_e(4)}\Pex/J\le47.150 .
\]
\begin{conjecture}\label{conj:B}
For fixed $a>1$ and every $E>0$, $\inf_{\mathcal G_a(E)}\Pex/J=g(e^{-E})$, where $g$ is the saturated ODE solution of Appendix~\ref{app:ode}.
\end{conjecture}
These chains have very large internal forces, so their total $P$ is $30$--$1300$ times larger (Table~\ref{tab:chains}), and they bound only $\Pex$.

\section{Numerical tests in WAG's own setting}\label{sec:numerics}
\paragraph{Random and adversarial tests.} We built full butterfly networks under Eqs.~(19)--(20) (the Hopfield graph and random structurally reversible graphs with 3--6 states, at 60 and 260 digits, including WAG's own label range $[-100,100]$), $20\,000$ random two-copy networks with several exits, and adversarial searches over all labels of butterflies with 2--4 bound states. No network violates Eq.~\eqref{eq:wag21} or any of Theorems~\ref{thm:L}, \ref{thm:A}, \ref{thm:W} and~\ref{thm:D}. The smallest ratios to the bounds are $1.36$ for $(P/\sigma)/E$, $1.0133$ for Theorem~\ref{thm:D}, and $1.002$ for Theorems~\ref{thm:A} and~\ref{thm:W}. The adversarial total-$P$ minima at small $E$ reproduce the linear-response ratios $\kappa_2/\kappa_D$ of Table~\ref{tab:total}. Samples, ranges and minima are in the Supplemental Material~\cite{SM}.

\paragraph{Hopfield's scheme.} For the canonical case, the Hopfield triangle in WAG's class (one bound and one activated state, all edges reversible), we computed the least total $P/\sigma$ at fixed $E$ by a continuation search, every point re-evaluated at 50 digits. At $a=e$ it is $3.2$ to $24$ times the bound of Theorem~\ref{thm:D} for $E$ between $0.1$ and $0.9$, and it diverges as $E\to\ln a$, the limit of a single proofreading stage (values in the Supplemental Material~\cite{SM}). The least cost per unit of $E$ on this front is $P/(\sigma E)=21.5$, at $E=0.18$. This is below $\kappa_2(e)=22.6$ because $\kappa_2$ is a slope as $E\to0$; at finite $E$ the ratio $P/(\sigma E)$ of a network can lie below its small-$E$ slope (Supplemental Material~\cite{SM}). In linear response the gap is at most the factor $\kappa_2/\kappa_D=3.15$ of Table~\ref{tab:total}, because the Hopfield triangle has the two-site topology that attains $\kappa_2$; at larger $E$ it reflects the finite depth of the scheme, which a topology-free bound cannot capture. The search values are upper bounds on the Hopfield optimum and lie above every proved bound.

\begin{table}[tbp]
\caption{Total $P$ in linear response. $\kappa_D=4(a^2+1)/[a(a-1)]$ is the proved constant (Theorems~\ref{thm:D} and~\ref{thm:M}); $\kappa_2=\kappa(a,1/a)$ is the linear-response optimum in the class and $\kappa_{\rm s}=\kappa(a,1/a^2)$ the optimum with barrier factors in $[1/a,a]$ (Theorem~\ref{thm:R}); both are slopes, not finite-$E$ bounds. The last column (butterfly) is the exact total $P/(\sigma E)$ at $E=10^{-6}$ of explicit reversible butterflies built from the $\kappa_2$ optimum; it lies slightly below $\kappa_2$. No realisation was computed at $\Delta=20$, where $\kappa_2$ and $\kappa_D$ agree to $10^{-4}$.}
\label{tab:total}
\begin{ruledtabular}
\setlength{\tabcolsep}{3pt}
\begin{tabular}{llllll}
$\Delta$ & $\kappa_D$ & $\kappa_{\rm s}$ & $\kappa_2$ & $\kappa_2/\kappa_D$ & butterfly\\
\hline
0.3 & 23.903094 & 24.025791 & 93.145449 & 3.8968 & 93.145401\\
1 & 7.184296 & 7.377333 & 22.613526 & 3.1476 & 22.613513\\
3 & 4.220017 & 4.264187 & 6.798976 & 1.6111 & 6.798972\\
8 & 4.001343 & 4.001659 & 4.167871 & 1.0416 & 4.167869\\
20 & 4.000000 & 4.000000 & 4.000406 & 1.0001 & --
\end{tabular}
\end{ruledtabular}
\end{table}

\begin{table}[tbp]
\caption{Recovery chains at $a=e$, $E=4$. The ODE value is $g(e^{-4})=46.2271390802$.}
\label{tab:chains}
\begin{ruledtabular}
\begin{tabular}{llll}
$M$ & $\Pex/J$ & $\Pex/(Jg)$ & total $P/J$ (reversible)\\
\hline
10 & 152.04000230 & 3.288977 & 5133.34\\
50 & 54.69143505 & 1.183102 & 9079.16\\
100 & 50.13339182 & 1.084501 & 16617.8\\
200 & 48.10699736 & 1.040666 & 31867.6\\
400 & 47.14966475 & 1.019956 & 62443.5\\
\end{tabular}
\end{ruledtabular}
\end{table}

\section{Scope}\label{sec:scope}
Corollary~\ref{cor:wag} is proved under (H1)--(H3). This section relaxes (H3) on the internal edges (Sec.~\ref{sec:selective}), then relaxes all three hypotheses to step-specific factors (Sec.~\ref{sec:stepspecific}), and finally states what the theorems do not cover (Sec.~\ref{sec:ooc}).

\subsection{Selective barriers}\label{sec:selective}
Relax (H3) on the internal edges: let the incorrect branch's internal edge pair $\{i,j\}$ carry rates $\lambda_{ij}K_{ij}$ and $\lambda_{ij}K_{ji}$, one factor $\lambda_{ij}=\lambda_{ji}$ per edge pair. This modulates the barrier of the transition and leaves its affinity $\ln(K_{ij}/K_{ji})$ unchanged. Let $P_{\rm int}$ be the Schnakenberg production of the correct branch's internal edges, and write $\mathcal D:=\sum_iJ_i(1-u_i)_+$, so that $\mathcal D\ge J(1-e^{-E})$ by Jensen's inequality.
\begin{lthm}{S}[selective barriers]\label{thm:S}
Assume (H1) and (H2), let $W$ be unscaled, and let every internal edge pair $\{i,j\}$ of the incorrect branch carry the rates $\lambda_{ij}K_{ij}$ and $\lambda_{ij}K_{ji}$, where $K_{ij}$, $K_{ji}$ are the correct branch's rates and $\lambda_{ij}=\lambda_{ji}\in[1/a,a]$. Then, for any number of exits,
\[
\Pex+P^C_{\rm int}\ \ge\ c\sum_iJ_i(1-u_i)_+\ \ge\ cJ(1-e^{-E}),
\]
with $c=4a/(a-1)$.
\end{lthm}
\begin{proof}
Repeating the derivation of (TT) with the selective rates adds $\sum_j(\lambda_{ij}-1)(f_{ji}u_j/u_i-f_{ij})$ to its right side. Carrying this term through Proposition~\ref{prop:master} and adding $P^C_{\rm int}=\sum_{\{i,j\}}T(f_{ij},f_{ji})$ gives Eq.~\eqref{eq:master} with $\sum f_{ji}C_{ji}$ replaced by $\sum_{\{i,j\}}\Xi_{ij}$, where, with $x=f_{ij}$, $y=f_{ji}$, $\varphi=F-H$ and $H'=F/u$,
\begin{multline*}
b\,\Xi_{ij}=bT(x,y)+\lambda_{ij}(H'_i-H'_j)(yu_j-xu_i)\\
+(x-y)(\varphi_i-\varphi_j).
\end{multline*}
$\Xi_{ij}$ is convex and 1-homogeneous in $(x,y)$, so $\Xi_{ij}\ge0$ for all $x,y>0$ iff $f^*(\alpha)+\beta\le0$, where $\Xi_{ij}=T(x,y)-\alpha x-\beta y$. Take the certificate of Theorem~\ref{thm:A}. If $u_i,u_j\ge1$, $\Xi_{ij}=T\ge0$. If $u_i,u_j<1$, put $\varrho=u_j/u_i=e^\upsilon$ and $\tilde c=c/b$; then $\alpha=\tilde cA'$ and $\beta=-\tilde cR'$ with $A'=\lambda(1-1/\varrho)-\upsilon$ and $R'=\lambda(\varrho-1)-\upsilon$. By the Hellinger step it suffices that $\tilde cA'<4$ and $4A'\le R'(4-\tilde cA')$. Since $R'-A'=\lambda(\varrho-1)^2/\varrho$, the second condition reads $Q(\lambda)\le0$ with
\[
Q(\lambda)=Y\lambda^2-\lambda\Bigl[2\upsilon\sinh\upsilon+\tfrac{(a-1)^2}{a}Y\Bigr]+\upsilon^2,
\]
with $Y=2(\cosh\upsilon-1)$.
$Q$ is convex in $\lambda$, so it suffices to check the endpoints. $Q(a)=\psi(\upsilon)=2(2a-1)(\cosh\upsilon-1)-2a \upsilon\sinh\upsilon+\upsilon^2$ and $a^2Q(1/a)=a\chi(\upsilon)$ with $\chi(\upsilon)=2(2-a)(\cosh\upsilon-1)-2\upsilon\sinh\upsilon+a \upsilon^2$. Both functions are even and vanish at $\upsilon=0$, and for $\upsilon>0$
\begin{align*}
\psi'(\upsilon)&=2(a-1)(\sinh\upsilon-\upsilon\cosh\upsilon)\\&\quad-2\upsilon(\cosh\upsilon-1)<0,\\
\chi'(\upsilon)&=-2(a-1)(\sinh\upsilon-\upsilon)\\&\quad-2\upsilon(\cosh\upsilon-1)<0 .
\end{align*}
For the first condition, $A'\le\lambda-1-\ln\lambda$, which is convex in $\lambda$; at $\lambda=a$ and $\lambda=1/a$, $4-\tilde cA'_{\max}$ equals $4a(\ln a-1+1/a)/b^2>0$ and $4a(a-1-\ln a)/b^2>0$. If $u_i<1\le u_j$, then $H'_j=\varphi_j=0$, so $\alpha=(\lambda H'_iu_i-\varphi_i)/b$ does not depend on $u_j$ and $\beta=-(\lambda H'_iu_j-\varphi_i)/b$ decreases in $u_j$ because $H'_i=c(1/u_i-1)>0$, so $u_j=1$ is the worst case, which was covered; the case $u_j<1\le u_i$ is symmetric because $f^*$ is increasing. The Fenchel--Young and DUAL terms are unchanged, and Eq.~\eqref{eq:jensen} completes the proof. All identities are checked symbolically and on random samples in 50-digit arithmetic (Supplemental Material~\cite{SM}).
\end{proof}
For $\lambda_{ij}\equiv1$ the edge terms reduce to $f_{ji}C_{ji}+f_{ij}C_{ij}\ge0$ and $P^C_{\rm int}$ is not needed; this is Theorem~\ref{thm:A}. The window is the exact range of the edge inequality: for small $\upsilon$, $Q(\lambda)=\upsilon^2(\lambda-a)(\lambda-1/a)+O(\upsilon^4)$, and since $f^*(\alpha)$ and the Hellinger bound $4\alpha/(4-\alpha)$ agree to second order in $\alpha$, the exact condition reads $f^*(\alpha)+\beta=\frac{\tilde c^2}{4}\upsilon^2(\lambda-a)(\lambda-1/a)+O(\upsilon^3)\le0$, which holds near $\upsilon=0$ iff $\lambda\in[1/a,a]$. Its lower end is also necessary for the bound of Theorem~\ref{thm:S} on $\Pex+P^C_{\rm int}$. For two bound states joined by one internal edge with symmetric rates (equal in both directions) and barrier factor $\lambda<1/a$ there are networks with $\Pex+P^C_{\rm int}<c\mathcal D$, while at $\lambda=1/a$ the constant $c$ is approached as $E\to0$ [the infimum of $(\Pex+P^C_{\rm int})/\mathcal D$ at fixed $\lambda\ne a$ is $4(a-1)/(\sqrt a-\sqrt\lambda)^2$; at $\lambda=a$ no two-site network has positive excess $\mathcal D$, and the formula diverges; proof in the Supplemental Material~\cite{SM}, with a numerical check]. The same formula reaches $c$ again at $\lambda=(2a-1)^2/a$, which is therefore the upper limit for two sites with symmetric internal rates. Above $\lambda=a$ the certificate fails. Adversarial searches at three and four bound states find violations below $1/a$ and above about $a^{1.4}$ and none inside $[1/a,a]$ (Supplemental Material~\cite{SM}).

Theorem~\ref{thm:S} is stated for the linear-response certificate. The certificates of Theorems~\ref{thm:L} and~\ref{thm:W} do not satisfy the edge inequality for $\lambda_{ij}\ne1$, so Theorem~\ref{thm:L} is not extended. Theorem~\ref{thm:S} nevertheless gives Eq.~\eqref{eq:wag21} on a range of $E$.

\begin{corollary}[WAG inequality under selective barriers]\label{cor:sel}
Under the hypotheses of Theorem~\ref{thm:S}, if $\lambda_{ij}\in[1/a,a]$ for every internal edge pair and there is a single exit, then $P/\sigma>E$ for $0<E<E^*(a)$, where $E^*(a)$ is the positive root of $c(1-e^{-E})=E$. $E^*(a)$ decreases from $+\infty$ as $a\to1$ to $3.9207$ as $a\to\infty$; $E^*(2)=7.997$ and $E^*(e)=6.316$.
\end{corollary}
\begin{proof}
By Eq.~\eqref{eq:Pdom} and Theorem~\ref{thm:S}, $P/\sigma\ge(\Pex+P^C_{\rm int})/J\ge c(1-e^{-E})$. The function $V(E)=c(1-e^{-E})-E$ is strictly concave with $V(0)=0$ and $V'(0)=c-1>0$, so it is positive exactly on $(0,E^*)$. The root increases with $c$, and $c=4a/(a-1)$ decreases from $\infty$ to $4$; at $c=4$ the root is $3.92069\ldots$.
\end{proof}
At $E=E^*(a)$, $\eps/\eps_0=e^{-E^*}<0.02$ for every $a$.

The incorrect branch obeys the same edge inequality, so the total-dissipation bound of Theorem~\ref{thm:D} survives selective barriers.
\begin{lthm}{M}[total dissipation under selective barriers]\label{thm:M}
Under the hypotheses of Theorem~\ref{thm:S}, for any number of exits,
\[
\Pex^D+P^D_{\rm int}\ \ge\ \frac{4}{ab}\sum_iJ_i(1-u_i)_+ ,
\]
and hence $P\ge\kappa_D\sum_iJ_i(1-u_i)_+\ge\kappa_DJ(1-e^{-E})$, with $\kappa_D=4(a^2+1)/[a(a-1)]$.
\end{lthm}
\begin{proof}
Exchange the roles of the branches as in Sec.~\ref{sec:total}: the incorrect branch is the base, with $u'_i=1/u_i$, $b_D=-b/a$ and barrier factors $\lambda'_{ij}=1/\lambda_{ij}$, which also lie in $[1/a,a]$. The derivation of $\Xi_{ij}$ in the proof of Theorem~\ref{thm:S} is algebraic and holds for either sign of $b$, so with the certificate of Theorem~\ref{thm:D} the edge term of the incorrect internal fluxes $(x,y)$ is $T(x,y)-\alpha x-\beta y$, where
\begin{align*}
\alpha&=[\lambda'(H'_i-H'_j)u'_i-(\varphi_i-\varphi_j)]/b_D,\\
\beta&=-[\lambda'(H'_i-H'_j)u'_j-(\varphi_i-\varphi_j)]/b_D,
\end{align*}
with $H'=\frac4b(1-1/u')$ and $\varphi=F-H=\frac4b\ln u'$ for $u'>1$, both zero for $u'\le1$. If $u'_i,u'_j>1$, put $\varrho=u'_j/u'_i=e^\upsilon$; since $\frac4b/|b_D|=\tilde c$, $\alpha=\tilde c[\lambda'(1-1/\varrho)-\upsilon]$ and $\beta=-\tilde c[\lambda'(\varrho-1)-\upsilon]$. These are the expressions bounded in the proof of Theorem~\ref{thm:S}, with $\lambda'\in[1/a,a]$ in place of $\lambda$, so $f^*(\alpha)+\beta\le0$. If $u'_i>1\ge u'_j$, then $\alpha$ does not depend on $u'_j$, and $\beta$ increases with $u'_j$ because $H'_i>0$ and $b_D<0$, so $u'_j=1$ is the worst case; the case $u'_j>1\ge u'_i$ is symmetric because $f^*$ is increasing, and if $u'_i,u'_j\le1$ the edge term is $T\ge0$. The site and product terms are those of Theorem~\ref{thm:D}. Adding Theorem~\ref{thm:S}, which bounds disjoint terms of $P$, gives $c+\frac4{ab}=\kappa_D$, and Jensen's inequality completes the proof.
\end{proof}
As in Corollary~\ref{cor:sel}, Theorem~\ref{thm:M} gives $P/\sigma>E$ for $0<E<E^*_D(a)$, the positive root of $\kappa_D(1-e^{-E})=E$: $E^*_D(2)=9.9995$, $E^*_D(e)=7.179$ and $E^*_D(10)=4.436$, with the same limit $3.9207$ as $a\to\infty$. Theorem~\ref{thm:M} and Theorem~\ref{thm:R} with $\lambda_0=1/a$ together bracket the small-$E$ constant under barrier factors in $[1/a,a]$:
\[
\kappa_D\le\liminf_{E\to0}\inf_{\mathcal G^{1/a}_a(E)}\frac{P}{\sigma E}\le\limsup_{E\to0}\inf_{\mathcal G^{1/a}_a(E)}\frac{P}{\sigma E}\le\kappa_{\rm s},
\]
with $\kappa_{\rm s}(a)=\kappa(a,1/a^2)$; the lower bound is $\kappa_D(1-e^{-E})/E\to\kappa_D$. For example $\kappa_{\rm s}(2)=10.192$ against $\kappa_D(2)=10$, and $\kappa_{\rm s}/\kappa_D$ is at most $1.027$ at the values of Table~\ref{tab:total}. As $a\to1$, $\ln(a)\,\kappa_{\rm s}(a)\to8=\lim\ln(a)\,\kappa_D(a)$, so $\kappa_{\rm s}/\kappa_D\to1$, whereas $\kappa_2/\kappa_D\to4$. As $a\to\infty$, $\kappa_{\rm s}=4+(4\sqrt5-4)a^{-1}+O(a^{-2})$ and $\kappa_D=4+4a^{-1}+O(a^{-2})$, so $\kappa_{\rm s}-\kappa_D=(4\sqrt5-8)a^{-1}+O(a^{-2})$, whereas $\kappa_2-\kappa_D=4\sqrt5\,a^{-1/2}+O(a^{-1})$ (Supplemental Material~\cite{SM}). Adversarial searches of the total $P$ with an independent factor on every internal edge (two to four bound states, $a=1.5$, $2$, $e$, $10$) give $\min P/[\sigma\kappa_D(1-e^{-E})]$ between $1.0085$ and $1.026$; no violation was found.

When all barrier factors are equal, the selective network maps exactly onto a network of the class with a larger discrimination factor.
\begin{proposition}[Uniform barriers]\label{prop:uniform}
Let every internal edge of the incorrect branch carry the same factor $\lambda_{ij}\equiv\mu\in(0,a)$, with a single exit, and suppose the map condition $W(\mu-1)<k_0(a-\mu)$ (automatic for $\mu\le1$). Let $\mathcal N'$ be the network of WAG's class with discrimination factor $a_\mu=a/\mu$, the same on-rates, internal labels and non-exit return labels, and the exit split
\[
k_0'=k_0+W\frac{1-\mu}{a-\mu},\qquad W'=W\frac{a-1}{a-\mu}.
\]
Then, with the empty-state occupation $\rho_1$ held fixed (the ratios below do not depend on the normalisation), the two networks have the same correct-branch occupations, $q'=\mu q$, the same one-way flux on every edge (hence the same $P$), $E'=E$, and $\sigma'=\sigma(a-1)/(a-\mu)$. Consequently
\begin{equation}\label{eq:uniform}
\frac{P}{\sigma}\ \ge\ \frac{a-1}{a-\mu}\Bigl[E+\frac{E^2}{2(a_\mu-1)}\Bigr].
\end{equation}
\end{proposition}
\begin{proof}
The correct branch is unchanged, since $k_0'+W'=k_0+W$. Divide the incorrect branch's balance equations by $\mu$ and set $q'=\mu q$. Internal fluxes $\mu K_{ij}q_i=K_{ij}q'_i$ are unchanged. Exchange fluxes are unchanged too, because $ak_{i\to1}/\mu=a_\mu k_{i\to1}$ for $i\ne n$ and $(ak_0+W)/\mu=a_\mu k_0'+W'$. So $\mathcal N'$ solves the same equations with the same one-way fluxes. Then $e^{-E'}=a_\mu q'_n/p_n=aq_n/p_n=e^{-E}$ and $\sigma'=W'p_n$. Theorem~\ref{thm:L} for $\mathcal N'$ gives Eq.~\eqref{eq:uniform}.
\end{proof}
For $\mu\in[1,a)$ the prefactor is at least $1$, so Eq.~\eqref{eq:wag21} holds for every $E>0$; Sec.~\ref{sec:stepspecific} shows that this needs no map condition. For $\mu\in[1/a,1]$, Eq.~\eqref{eq:uniform} gives $P/\sigma>E$ whenever $E>E_\mu:=2(a-\mu)(1-\mu)/[\mu(a-1)]$, and Theorem~\ref{thm:M} covers $E<E^*_D(a)$. Every $E$ is covered if $E_\mu<E^*_D(a)$. Since $E_\mu$ decreases in $\mu$ and $E_{1/a}=2(a-1/a)$, this holds for every $\mu\in[1/a,1]$ when $a<a_c=3.3790$, the root of $2(a-1/a)=E^*_D(a)$ ($3.2084$ with $E^*(a)$ of Corollary~\ref{cor:sel} alone). It holds at every $a$ when $\mu\ge\max(1/a,\mu_\infty)$, with $\mu_\infty=2/(2+E^*_\infty)=0.33780$, where $E^*_\infty=3.92069$ is the root of $4(1-e^{-E})=E$. Indeed, $E^*_D(a)\ge E^*(a)$, and since $E^*(a)$ decreases to $E^*_\infty$ (Corollary~\ref{cor:sel}), $1-e^{-E^*(a)}\ge1-e^{-E^*_\infty}=E^*_\infty/4$, so $E^*(a)\ge aE^*_\infty/(a-1)$, while $E_\mu<2a(1-\mu)/[\mu(a-1)]\le aE^*_\infty/(a-1)$ for $\mu\ge\mu_\infty$.

All identities of Proposition~\ref{prop:uniform} hold to relative accuracy $10^{-47}$ on $6000$ random networks at 50 digits (Supplemental Material~\cite{SM}).

The bound \eqref{eq:uniform} does not need the map condition: Corollary~\ref{cor:own} of Sec.~\ref{sec:stepspecific} gives it for every $\mu\in(0,a)$; only the exact map needs $W(\mu-1)<k_0(a-\mu)$. What remains open is Eq.~\eqref{eq:wag21} at $E>E^*_D(a)$ in two cases: under non-uniform barriers, which need three or more bound states, and under uniform barriers with $1/a\le\mu<\mu_\infty$ and $a>a_c$. The map also transfers Theorem~\ref{thm:D}, but only with the constant $\frac{a-1}{a-\mu}\kappa_D(a/\mu)$ ($3.78$ at $a=2$, $\mu=1/2$), which Theorem~\ref{thm:M} replaces by $\kappa_D(a)=10$.

For weak discrimination, Eq.~\eqref{eq:wag21} fails in WAG's lumped bookkeeping when the barrier factors lie far below $1/a$. The two-site infimum above tends to $4(a-1)/a$ as $\lambda\to0$, which is below $1$ for $a<4/3$. That infimum bounds $(\Pex+P^C_{\rm int})/\mathcal D$, while the violations concern $P/(\sigma E)$, and for a single exit $\mathcal D/(\sigma E)=(1-e^{-E})/E<1$; so violations can occur at larger $a$ than the infimum alone suggests. In two-site searches of the total $P$ with barrier factors down to $a^{-100}$, violations occur up to $a=1.44$ and not at $a\ge1.46$, that is, only for $\Delta\lesssim0.37$; at $a=1.2$, factors no smaller than $a^{-10}$ give no violation (all minima in the Supplemental Material~\cite{SM}). Proposition~\ref{prop:uniform} explains the violation: the network maps onto a network of the class whose speed is larger by $(a-\mu)/(a-1)\to a/(a-1)$. These networks are driven (net exit current $0.18$--$0.63\sigma$) but carry substantial product rebinding. With the product's chemical potential specified (Sec.~\ref{sec:model}), they violate Eq.~\eqref{eq:wag21} only if the product-release affinity $A_p$ is below $0.21\,k_BT$ ($a=1.1$) to $0.99\,k_BT$ ($a=1.44$).

Selective barriers lower the least total dissipation: at $a=2$ the linear-response optimum falls from $\kappa_2(2)=35.20$ with identical barriers to $\kappa_{\rm s}(2)=10.192$ with barrier factors in $[1/a,a]$. Searches of the full problem at two bound states reach $10.19$ at $E=10^{-3}$, and unconstrained searches give $P/(\sigma E)=9.3$ at $E=0.32$, above the floor $8.55$ that Theorem~\ref{thm:M} gives there (all values in the Supplemental Material~\cite{SM}).

\subsection{Step-specific factors}\label{sec:stepspecific}
Real proofreading enzymes discriminate step by step~\cite{BKI2017}. Let the incorrect branch carry
\begin{equation}\label{eq:G1}
\begin{aligned}
&k_{1\to i_D}=\gamma_ik_{1\to i_C},\qquad k_{i_D\to1}=a_ik_{i_C\to1}\ (i\ne n),\\
&k_{n_D\to1}=a_nk_0+\omega W,\qquad k_{i_D\to j_D}=\lambda_{ij}K_{ij},
\end{aligned}
\end{equation}
with all factors positive, and let the error be the ratio of product fluxes, $\eps=\omega\pi(n_D)/\pi(n_C)$, as in WAG's own test [their Eqs.~(22)--(23)]. The class is $\gamma_i=\omega=\lambda_{ij}=1$, $a_i=a$. For any numbers $\psi_i$, the substitution $q'_i=e^{\psi_i}q_i$ together with
\begin{equation}\label{eq:gauge}
a'_i=a_ie^{-\psi_i},\qquad\omega'=\omega e^{-\psi_n},\qquad\lambda'_{ij}=\lambda_{ij}e^{-\psi_i}
\end{equation}
($\gamma_i$ unchanged) leaves every one-way flux, and hence $P$, $\sigma$ and $\eps$, unchanged; the factors are defined only up to this gauge. Separate the exit's lumped label into its substrate channel ($a_nk_0$) and its product channel ($\omega W$). Suppose that every cycle of substrate channels (every cycle that does not use a product channel) has the same affinity in the two branches, as when the same fuel drives both. Then the bound states carry energy shifts $\phi_i$ with $a_i/\gamma_i=e^{\phi_i}$ (for the exit, $a_n$ is the factor on $k_0$) and $\lambda_{ij}/\lambda_{ji}=e^{\phi_i-\phi_j}$; the product factor $\omega$ is not constrained. The gauge $\psi=\phi$ makes every internal factor symmetric. With the product channels removed ($W\to0$) and every cycle affinity set to zero, every bound state is in equilibrium with the free substrates, $q_i/p_i=e^{-\phi_i}$, and the ratio of the product fluxes $\omega Wq_n$ and $Wp_n$ is the zero-drive error
\begin{equation}\label{eq:epseq}
\eps_{\rm b}=\omega e^{-\phi_n}=\omega\gamma_n/a_n .
\end{equation}
Inside the class $\eps_{\rm b}=\eps_0=1/a$. Like $\eps_0$, it is not the error of the operating network at equilibrium, which for $W>0$ includes the product channel (Sec.~\ref{sec:model}; Proposition~\ref{prop:nec}).

\begin{lemma}[site transfer]\label{lem:transfer}
Let $(F,H)$ satisfy PAIR and DUAL at factor $\bar a>1$, $\bar b=\bar a-1$, with $F\ge0$ and $F=H=0$ on $[1,\infty)$. Then $f^*(\beta F+H/\bar b)\le[F(g/u-1)+H]/\bar b$ for all $u>0$, whenever $\beta\le1$ and $g\ge\max(1,1+\beta\bar b)$.
\end{lemma}
The proof (convexity of $f^*$ along $g=1+\beta\bar b$, and monotonicity in $g$) is in the Supplemental Material~\cite{SM}.

\begin{lthm}{G}[step-specific factors]\label{thm:G}
Consider a single-exit network with the factors of Eq.~\eqref{eq:G1}, and suppose that a gauge makes every internal factor equal to one, $\lambda'_{ij}=1$ (every internal rate out of state $i$ carries the same factor $e^{\psi_i}$). Let $\bar a>1$ satisfy $a'_i\le\bar a$ and $\bar a\gamma_i\ge\max(1,a'_i)$ for every state $i$ joined to vertex~$1$, and put $a''=\min(\bar a,\bar a\gamma_n)$,
\[
\Gamma=\frac{a''-\omega'+(k_0/W)(a''-a'_n)}{\bar a-1},\qquad \bar E=\ln\frac{\omega'/\bar a}{\eps}.
\]
Then
\[
\frac{P}{\sigma}\ \ge\ \frac{\Pex}{J}\ \ge\ \Gamma\Bigl[\bar E+\frac{\bar E^2}{2(\bar a-1)}\Bigr]\qquad(\bar E\ge0),
\]
and the same holds with the right-hand sides of Theorems~\ref{thm:A} and~\ref{thm:W} (and of Theorem~\ref{thm:B} when $\bar a$ is one of its four values) at $\bar a$ and $\bar E$. If instead the gauged internal factors are symmetric, $\lambda'_{ij}=\lambda'_{ji}\in[1/\bar a,\bar a]$, then $(\Pex+P^C_{\rm int})/J\ge\Gamma\frac{4\bar a}{\bar a-1}(1-e^{-\bar E})$. If $\Gamma\le0$ or $\bar E<0$, the bounds are trivial.
\end{lthm}
\begin{proof}
In the gauge put $u_i=\bar aq'_i/p_i$. Multiplying the incorrect balance at $i$ by $p_i/q'_i$ and subtracting Eq.~\eqref{eq:R} gives the analogue of (TT),
\[
(a'_i-1)U_i+(\omega'_i-1)J_i=r_i\Bigl(\frac{\bar a\gamma_i}{u_i}-1\Bigr)+\sum_jf_{ji}\Bigl(\frac{u_j}{u_i}-1\Bigr),
\]
with $\omega'_n=\omega'$. Re-split the exit's lumped label as $a'_nk_0+\omega'W=a''k''+\omega''W''$ with $k''+W''=k_0+W$; the product weight $W''p_n(a''-\omega'')=J(a''-\omega')+U_n(a''-a'_n)$ does not depend on the split (the choice $\omega''=0$ has $W''\ge0$ exactly when $\Gamma\ge0$). Run the proof of Proposition~\ref{prop:master} with $\bar b$ in place of $b$, using a certificate of the class at $\bar a$. The edge terms $C_{ji}$ are those of the class, so PAIR is unchanged. The site terms carry $\beta_i=(a'_i-1)/\bar b$ [$\beta_n=(a''-1)/\bar b$] and $\bar a\gamma_i$ in place of $a$, and DUAL at each site follows from Lemma~\ref{lem:transfer}. The product term becomes $[J(a''-\omega')+U_n(a''-a'_n)]F(u_n)/\bar b=\Gamma JF(u_n)$, with $U_n=(k_0/W)J$, and $u_n=e^{-\bar E}$. For symmetric $\lambda'$ the edge inequality of Theorem~\ref{thm:S} involves only $(F,H)$, $\bar b$ and $\lambda'$. Details and a 50-digit check of the identity are in the Supplemental Material~\cite{SM}.
\end{proof}

\begin{corollary}[zero-drive reference]\label{cor:own}
Let the incorrect branch differ by a common energy shift of the bound states, $a_i/\gamma_i=e^{\phi}$ for every state $i$ joined to vertex~$1$ (for the exit, $a_n$ is the factor on $k_0$), by a uniform barrier factor $\lambda_{ij}\equiv\mu<e^\phi$, and by a catalytic factor $\omega$; every cycle of substrate channels then has the same affinity in both branches. Suppose that $\gamma_i\le1$ and $a_i\ge\mu$ for every state joined to vertex~$1$ (the site conditions; at the exit, $a_n\ge\mu$ is the exit-barrier condition), and that $\omega<a_n$. Then with $\eps_{\rm b}=\omega e^{-\phi}$ and $E_{\rm b}=\ln(\eps_{\rm b}/\eps)$,
\[
\frac{P}{\sigma}\ \ge\ \frac{a_n-\omega}{e^\phi-\mu}\Bigl[E_{\rm b}+\frac{E_{\rm b}^2}{2(e^\phi/\mu-1)}\Bigr]\qquad(E_{\rm b}\ge0).
\]
In particular WAG's inequality holds with $\eps_{\rm b}$ as reference whenever $a_n-\omega\ge e^\phi-\mu$, for example when $\gamma_n=1$ and $\omega\le\mu$.
\end{corollary}
\begin{proof}
Theorem~\ref{thm:G} with the gauge $\psi_i\equiv\ln\mu$ and $\bar a=e^\phi/\mu$: then $\lambda'=1$, $a'_i=a_i/\mu\le\bar a$, $\bar a\gamma_i=a'_i\ge1$, $a''=a'_n$ and $\omega'/\bar a=\eps_{\rm b}$.
\end{proof}
Corollary~\ref{cor:wag} is the case $e^\phi=a$, $\mu=\omega=\gamma_i=1$, and Eq.~\eqref{eq:uniform} is the case $e^\phi=a$, $\omega=\gamma_i=1$, now without the map condition of Proposition~\ref{prop:uniform}.

The prefactor $\Gamma$ in Theorem~\ref{thm:G} is not always needed for the unit inequality. With unit gauged internal factors the A and L forms of Theorem~\ref{thm:G}, divided by $\Gamma\bar E$, cross at a unique $E_c>0$, so $P/\sigma\ge\bar E$ whenever $\Gamma\ge[1+E_c/(2\bar a-2)]^{-1}$, a threshold below $1$ ($0.398$ at $\bar a=2$). Conversely, on the uniform slice of Corollary~\ref{cor:own} ($\gamma_i=1$, $a_i=e^\phi$, $\bar a=e^\phi/\mu$), inverting the map of Proposition~\ref{prop:uniform} turns near-optimal two-site networks of Theorem~\ref{thm:R} into violations of $P/\sigma\ge E_{\rm b}$ for every $\Gamma<1/\kappa_2(\bar a)$ ($0.0284$ at $\bar a=2$). For $\Gamma\ge0$ and $\bar E>0$, Theorem~\ref{thm:G} also extends to the total $P$: a mirrored site transfer adds $\Gamma\frac{4}{(\bar a-1)a''}(1-e^{-\bar E})$ to each of its bounds on $P/\sigma$ (Supplemental Material~\cite{SM}).

\begin{proposition}[necessity of $\omega<a_n$]\label{prop:nec}
(i) A single exit joined only to vertex~$1$ with $\omega>a_n$ has $P=0$ exactly in WAG's bookkeeping, and $E_{\rm b}=\ln(\eps_{\rm b}/\eps)=\ln[(a_nk_0+\omega W)/(a_n(k_0+W))]>0$, which tends to $\ln(\omega/a_n)$ as $W/k_0\to\infty$. (ii) With product release resolved and both products released at the same affinity, the net error of this network is $\eps_{\rm net}=\Theta G(1+x)/(G+\Theta x)$ at every drive, with $G=\gamma_n$, $\Theta=\eps_{\rm b}$ and $x=W/k_0$. So $P_{\rm res}/\sigma_{\rm net}\to0$ as the release affinity tends to zero, while $\ln(\eps_{\rm b}/\eps_{\rm net})=\ln[(G+\Theta x)/(G(1+x))]$ stays fixed, and it is positive iff $\omega>a_n$.
\end{proposition}
\begin{proof}
(i) The lumped chain is a tree, hence detailed-balanced, and $\eps/\eps_{\rm b}=a_n(k_0+W)/(a_nk_0+\omega W)$. (ii) Supplemental Material~\cite{SM}.
\end{proof}

\begin{figure}[tbp]
\includegraphics[width=\columnwidth]{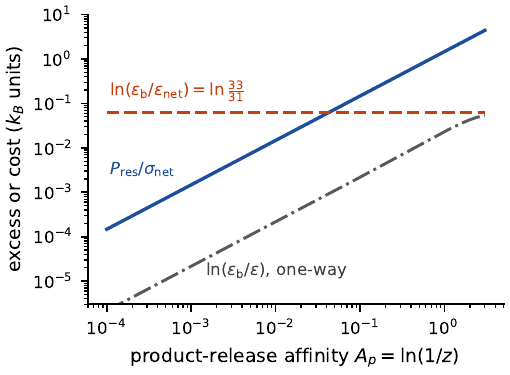}
\caption{The two-site network of Proposition~\ref{prop:stall}, against the product-release affinity $A_p=\ln(1/z)$. The resolved entropy production per net correct product and the one-way excess $\ln(\eps_{\rm b}/\eps)$ vanish as $A_p\to0$; the net-current excess $\ln(\eps_{\rm b}/\eps_{\rm net})=\ln(33/31)$ does not. Exact closed forms; all quantities in units of $k_B$.}
\label{fig:stall}
\end{figure}

Part (ii) needs $\omega>a_n$ for one bound state. With two bound states the net-current error escapes the reference already for $\mu<\omega<a_n$.
\begin{proposition}[net-current error at vanishing cost]\label{prop:stall}
Let each branch have bound states $s$ and $n$, with product release from $n$ resolved as a separate channel. Correct branch: binding and unbinding rates $1$, $1$ at $s$ and $\frac1{20}$, $\frac1{20}$ at $n$, internal rates $1$, $1$, product release $1$ and rebinding $z$. Incorrect branch: unbinding rates doubled, internal rates $\frac12$, $\frac12$, product release $1$ and rebinding $z/2$; so $a_i=2$, $\gamma_i=1$, $\mu=\frac12$, $\omega=1<a_n$, and both branches have product-cycle affinity $\ln(1/z)$. Then for every $0<z<1$ the net-current error is $\eps_{\rm net}=31/66$, below $\eps_{\rm b}=1/2$, while the one-way excess $\ln(\eps_{\rm b}/\eps)$ is positive and tends to $0$ as $z\to1$, and $P_{\rm res}/\sigma_{\rm net}=(97/66)\ln(1/z)\to0$.
\end{proposition}
\begin{proof}
At $z=1$ every channel is balanced, with bound-state weights $1$ (correct) and $\frac12$ (incorrect) relative to the empty state, so $\eps_{\rm b}=\frac12$ is the equilibrium one-way error. Write each occupation as its equilibrium weight times a potential, with the empty state at potential $1$. A substrate or internal channel then carries net flux equal to its equilibrium one-way flux (its conductance) times the potential difference, and the product channel connects $n$ to potential $z$. The substrate network seen from $n$ has conductance $G_C=\frac1{20}+\frac12=\frac{11}{20}$ in the correct branch and $G_D=\frac1{20}+\frac15=\frac14$ in the incorrect one (direct edge in parallel with the feeder path in series); the product conductances are $w_C=1$ and $w_D=\frac12$. The net product flux is $wG(1-z)/(G+w)$ times the empty-state probability: $\frac{11}{31}(1-z)$ and $\frac16(1-z)$, whose ratio is $\frac{31}{66}$. The exit potentials are $1-\frac{20}{31}(1-z)$ and $1-\frac23(1-z)$, so $\eps=\frac12[1-\frac23(1-z)]/[1-\frac{20}{31}(1-z)]<\frac12$. Every passive term of $P_{\rm res}$ telescopes to zero by Kirchhoff's law, leaving $(J_C+J_D)\ln(1/z)$.
\end{proof}
Proposition~\ref{prop:stall} concerns the error defined by net product currents, measured from the equilibrium one-way reference $\eps_{\rm b}$. It contradicts no theorem above. The theorems bound the excess of the one-way error, which here vanishes with the cost (Fig.~\ref{fig:stall}). Product rebinding also adds to the lumped on-rate of $n$, which is $\frac1{20}+z$ in the correct branch and $\frac1{20}+\frac z2$ in the incorrect one, so the lumped network lies outside the equal-on-rate hypotheses. For networks whose substrate and internal channels are detailed-balanced and whose two product channels are driven by a common $z$, $\eps_{\rm net}/\eps_{\rm b}=[G_D/(G_D+w_D)]/[G_C/(G_C+w_C)]$ at every drive, so a positive net excess requires $G_D/G_C<w_D/w_C$. With equal on-rates, a common factor $a$ and a uniform barrier factor $\mu\le a$, the conductance factors are $1$ on exchange edges, $\mu/a$ on internal edges and $\omega/a$ on the product channel; Rayleigh monotonicity excludes a positive net excess for $\omega\le\mu$, and two-site networks reach it for every $\mu<\omega<a$ (Supplemental Material~\cite{SM}). Hence, with resolved bookkeeping and reference $\eps_{\rm b}$, no bound of WAG type holds for the net-current error when $\mu<\omega<a_n$.

\paragraph{Outside the hypotheses.} Adversarial searches with 50-digit re-evaluation (Supplemental Material~\cite{SM}) find $(P/\sigma)/E_{\rm b}\ge1.69$ inside the hypotheses of Corollary~\ref{cor:own} with $a_n-\omega\ge e^\phi-\mu$. Without the exit-barrier condition $a_n\ge\mu$ (as in T7) they reach $(P/\sigma)/E_{\rm b}\sim10^{-9}$; without the site conditions at the other binding sites they find violations only at weak discrimination ($e^\phi\approx1.01$, minimum $0.063$; none for $e^\phi\ge e$). At the gauge used by the searches every violating point has $\bar E<0$, so Theorem~\ref{thm:G} is trivial there.

\paragraph{WAG's step-specific test.} WAG sampled factors on every edge and on the product rate [their Eqs.~(22)--(23)] and found Eq.~\eqref{eq:wag21} broken. The reference printed in the published article omits the catalytic factor (their $\alpha_W$, our $\omega$), which their error carries. Repeating their sampling with factors log-uniform in $[e^{-L},e^{L}]$, $L\le5$ (Supplemental Material~\cite{SM}), $5.5$--$17.1\%$ of the networks with $E>0$ violate Eq.~\eqref{eq:wag21} against the printed reference. Against $\eps_{\rm b}=\omega\gamma_n/a_n$ [Eq.~\eqref{eq:epseq}] the violations fall to $0$--$1.6\%$ when $\omega<a_n$ (minimum ratio $0.057$; none at $\Delta\ge3$, $L\le1$), and are $16$--$23\%$, with $P\approx0$, when $\omega>a_n$ (Proposition~\ref{prop:nec}). Against $\eps_{\rm b}$ with $\omega<a_n$, every remaining violation has factors outside the hypotheses of Theorem~\ref{thm:G}.

\paragraph{Real enzymes.} Table~\ref{tab:enzymes} applies these results to the kinetic models of Banerjee, Kolomeisky and Igoshin~\cite{BKI2017}. Their rate tables agree with Table~I of Pi\~neros and Tlusty~\cite{PinerosTlusty2020} except for T7's $f_{-1}$; as in Ref.~\cite{PinerosTlusty2020}, the missing reverse rates are fixed by the cycle affinities $\Delta\mu_{\rm KPR}=20$ and $\Delta\mu_p=26$ (ribosome) or $11$ (T7). The three ribosome models satisfy the hypotheses of Corollary~\ref{cor:own}, but their error lies above $\eps_{\rm b}$: $E_{\rm b}\approx-6$, and for the wild type $E_{\rm b}$ stays between $-6.14$ and $-6.39$ for $\Delta\mu_{\rm KPR}\in[10,30]$ and $\Delta\mu_p\in[15,35]$. They dissipate about $\Delta\mu_p$ per product without reaching an error below $\eps_{\rm b}$. This agrees with the finding of Ref.~\cite{BKI2017} that these enzymes favour speed over accuracy: the wild-type ribosome could reach an error about $50$ times lower, but only about $500$ times more slowly.

T7 DNA polymerase lies outside the hypotheses: its gauged exit factor is far below its barrier factor. Whether it beats $\eps_{\rm b}$ depends on the factor $f_{-1}$ on its first unbinding rate, which is poorly constrained. $E_{\rm b}=6.24$ for $f_{-1}=10^{-5}$ (Ref.~\cite{BKI2017}; then $\omega>a_n$, and the net incorrect flux is negative at $\Delta\mu_p=11$), $3.95$ for $f_{-1}=10^{-4}$ (Ref.~\cite{PinerosTlusty2020}, chosen to keep that flux positive), and $-4.69$ for $f_{-1}=1$ (implied by Ref.~\cite{YKI2022}). WAG's own test uses the printed reference $\gamma_n/a_n$, without $\omega$. Against it the excess $E_{\rm WAG}$ is $5.25$ to $16.2$, so the lumped $P/\sigma=0.0066$ violates Eq.~\eqref{eq:wag21} for every $f_{-1}$, consistent with WAG's report that T7 lies below their diagonal. Measured from $\eps_{\rm b}$, the lumped bookkeeping violates it only if $f_{-1}\le10^{-4}$. In that bookkeeping T7's production cycle collapses onto one edge pair with almost no net current. Per net product, with release resolved, T7 dissipates $11.0$, above its net excess $E_{\rm b}=4.19$ ($f_{-1}=10^{-4}$).

For Theorem~\ref{thm:G} the table lists $\bar E^*$, the largest $\bar E$ over all admissible gauges and values of $\bar a$ (Supplemental Material~\cite{SM}). It is negative for the ribosomes and for T7 with $f_{-1}=1$, so the theorem is trivial there. For T7 with $f_{-1}\le10^{-4}$, $\bar E^*\approx4$, but $\Gamma\approx4\times10^{-6}$; at the gauge that maximises $\bar E$ the bound is at most $2.9\times10^{-5}$, far below the lumped $P/\sigma=0.0066$.

\begin{table*}[tbp]
\caption{Enzyme models of Ref.~\cite{BKI2017}. $\eps$: one-way error (ratio of one-way product fluxes); $\eta$: net error (net incorrect production over net total production); $\eps_{\rm b}$: zero-drive reference, Eq.~\eqref{eq:epseq}; $E_{\rm b}=\ln(\eps_{\rm b}/\eps)$; $E_{\rm WAG}=\ln[(\gamma_n/a_n)/\eps]$, against WAG's printed reference (lumped labels); $\bar E^*$: largest $\bar E$ of Theorem~\ref{thm:G} over admissible gauges and $\bar a$ (lumped form); $P/\sigma$: lumped; $P_{\rm res}/\sigma_{\rm net}$: per net product, release resolved; hyp.: hypotheses of Corollary~\ref{cor:own}. T7 rows differ only in $f_{-1}$.}
\label{tab:enzymes}
\begin{ruledtabular}
\begin{tabular}{llllllllll}
model & $\eps$ & $\eta$ & $\eps_{\rm b}$ & $E_{\rm b}$ & $E_{\rm WAG}$ & $\bar E^*$ & $P/\sigma$ & $P_{\rm res}/\sigma_{\rm net}$ & hyp.\\
\hline
ribosome WT & $8.65\times10^{-4}$ & $8.64\times10^{-4}$ & $1.45\times10^{-6}$ & $-6.39$ & $-1.14$ & $-6.61$ & 24.98 & 26.55 & yes\\
ribosome HYP & $7.12\times10^{-5}$ & $7.12\times10^{-5}$ & $2.14\times10^{-7}$ & $-5.81$ & $1.18$ & $-6.03$ & 24.83 & 26.40 & yes\\
ribosome ERR & $2.48\times10^{-2}$ & $2.42\times10^{-2}$ & $5.40\times10^{-5}$ & $-6.13$ & $-0.85$ & $-6.35$ & 34.50 & 36.19 & yes\\
T7, $f_{-1}=10^{-5}$ & $7.50\times10^{-8}$ & $-8.57\times10^{-8}$ & $3.84\times10^{-5}$ & $6.24$ & $16.2$ & $4.02$ & 0.0066 & 11.01 & no\\
T7, $f_{-1}=10^{-4}$ & $7.37\times10^{-8}$ & $5.79\times10^{-8}$ & $3.84\times10^{-6}$ & $3.95$ & $13.9$ & $3.95$ & 0.0066 & 11.01 & no\\
T7, $f_{-1}=1$ & $4.16\times10^{-8}$ & $4.18\times10^{-8}$ & $3.84\times10^{-10}$ & $-4.69$ & $5.25$ & $-4.69$ & 0.0066 & 11.01 & no\\
\end{tabular}
\end{ruledtabular}
\end{table*}

\subsection{Outside the hypotheses: choice of reference}\label{sec:ooc}
Outside the hypotheses of Theorem~\ref{thm:G} the theorems do not apply. WAG reported that asymmetries outside their Eqs.~(19)--(20) [their Eqs.~(22)--(23)], as in polymerase data~\cite{BKI2017}, can violate Eq.~\eqref{eq:wag21} when $\eps_0$ is computed from their equilibrium formula~\cite{WAG2018}. Outside the class that formula need not equal the network's own closed-system error $\eps_c=\lim_{W\to0}\eps$, and neither need equal the equilibrium error of the operating network. We evaluated three networks outside the class, each with one type of asymmetry (an internal-edge asymmetry, a non-uniform return factor, or a catalytic asymmetry $W_D\ne W_C$) and each with an error below $\eps_0=1/a$. None has an error below its own closed-system error: $\ln(\eps_c/\eps)\le0$ in each (exact rationals and ball arithmetic; Supplemental Material~\cite{SM}).

Energetic discrimination~\cite{SartoriPigolotti2013}, in which the incorrect substrate's bound states are shifted in energy, gives an equilibrium error below $1/a$ without dissipation. Consider a Hopfield triangle at $a=3$ with exact rational rates, in which the incorrect branch differs by energy shifts of its bound states and symmetric barrier factors. It has $P/\sigma=3.2\times10^{-30}$ while $\ln(\eps_c/\eps)=0.3756$ and $\ln[(1/a)/\eps]=1.6472$ (exact rationals and ball arithmetic). The product rate dominates unbinding from the exit ($W/k_0=8.0\times10^{10}$), both branches are in detailed balance at the operating point, and the one-way product flux $\sigma=W\pi(n_C)$ is balanced by product rebinding contained in the lumped injection $r_n$, so the net exit current vanishes ($-7\times10^{-21}\sigma$). Its catalytic factor is $\omega=1$ and its exit unbinding factor is $a_n=1+7.2\times10^{-10}$, at the boundary $\omega=a_n$ of Proposition~\ref{prop:nec}. The network is at equilibrium, and its error is its own equilibrium error; removing the product channel gives a different, driven network, which is why $\eps_c$ is not that error. With the product chemical potential specified as above, the network violates Eq.~\eqref{eq:wag21} only if the product-release affinity is below $0.076\,k_BT$ (rebinding at least $92.7\%$ of release). A second instance and the full accounting are in the Supplemental Material~\cite{SM}. Measured from the zero-drive reference of Sec.~\ref{sec:stepspecific}, this instance has no excess: $E_{\rm b}=\ln(\eps_{\rm b}/\eps)=-7.2\times10^{-10}$ (the second instance has $E_{\rm b}=-\ln3$). Outside the class, $1/a$ and $\eps_c$ can therefore fail as references, and net production should be counted. Inside the class neither issue arises, because Corollary~\ref{cor:wag} bounds the lumped entropy production, which is the smaller one.

\section{Relation to prior work}\label{sec:prior}
\paragraph{Wong, Amir and Gunawardena~\cite{WAG2018}.} WAG's Eq.~(17), proved in their Appendix~B, states that $\sigma\ln(\eps^{-1})\precsim P$ as $x\to\infty$ for every dissociation-based mechanism [their Eq.~(8)] whose error obeys $\eps\prec x^{-1}$ [their Eq.~(16)], outside a parameter set of measure zero. It covers a broader class than their Eqs.~(19)--(20), including internal discrimination, but it compares leading orders in $x$: it fixes neither constants nor finite-$x$ corrections. It bounds the larger excess $\ln(1/\eps)=E+\ln a$, but only up to an unspecified constant. Corollary~\ref{cor:wag} is the finite counterpart for the narrower class: it holds at every $a>1$ and every choice of labels, with constant $1$, reference $\eps_0=1/a$ and the additional term $E^2/[2(a-1)]$, and Theorems~\ref{thm:A} and~\ref{thm:D} give near-equilibrium constants that are sharp for the exchange dissipation. Neither statement implies the other.

\paragraph{Murugan, Huse and Leibler.} In Ref.~\cite{MuruganHuseLeibler2012} they relate speed, dissipation and error in proofreading schemes through an analogy with microtubule growth, and find a regime in which an exponential speed-up costs a somewhat larger error. In Ref.~\cite{MuruganHuseLeibler2014} they study discrimination in general networks of discrete states: as the energy of one state is varied, its occupancy passes through discrete discriminatory regimes, including anti-proofreading, whose number and properties are limited by the network topology and which external chemical potentials can switch. They do not bound dissipation per product.

\paragraph{Sartori and Pigolotti~\cite{SartoriPigolotti2015}.} They derive, for general copying protocols, the exact relation
\[
\eta=\eta_{\rm eq}\exp[-\Delta S^{w}_{\rm tot}+(\Delta W^{w}-\Delta F_{\rm eq})/T],
\]
with entropy production and work counted \emph{per wrong incorporation}. In the error-correction regime this gives $\Delta S^{w}_{\rm tot}\gtrsim\ln(\eta_{\rm eq}/\eta)$ per wrong product. Eq.~\eqref{eq:wag21} instead charges entropy \emph{per correct product}, which, within WAG's class and for a single exit, is more demanding by the factor $J/J_W=ae^{E}$. Within WAG's class our Corollary implies a per-wrong-product cost $\ge ae^EE$. Sartori and Pigolotti's relation also covers kinetic and energetic discrimination outside WAG's class, with step-specific barriers and their equilibrium error $\eta_{\rm eq}$ as reference; it is the closest general second-law statement for step-specific factors. Per correct product, a bound of WAG type holds there under the hypotheses of Theorem~\ref{thm:G}, with the zero-drive reference $\eps_{\rm b}$, and fails outside them (Proposition~\ref{prop:nec}). Neither result implies the other in general.

\paragraph{Berx and Proesmans~\cite{BerxProesmans2024EPL}.} They bound the Fano factor of product formation in discriminatory networks with irreversible catalysis, using a thermodynamic uncertainty relation with the reversible entropy production per product and the error fraction.

\paragraph{Fixed schemes and numerical trade-offs.} Yu, Kolomeisky and Igoshin~\cite{YKI2022} bound futile cycles per product for Hopfield and multistage schemes at fixed discrimination factors. Their bound uses the structure of each scheme; ours holds for every topology of WAG's class and therefore applies to each such scheme that lies in the class, without using its structure. Their bounds also allow step-specific factors, but they bound the number of futile cycles at large driving, against the best error without proofreading; Theorem~\ref{thm:G} bounds the entropy production per correct product at any driving. Other fixed-scheme analyses map error, speed, noise and dissipation in specific proofreading networks~\cite{MKI2019,KBG2022}, and numerical studies compute speed--error--dissipation Pareto fronts~\cite{CMP2023,BerxProesmans2024JRSI,CuiMehta2018} or dissipation--efficiency--error trade-offs~\cite{RaoPeliti2015} for given topologies; Rao and Peliti also stress the energetic/kinetic distinction of Ref.~\cite{SartoriPigolotti2013}. Banerjee, Kolomeisky and Igoshin~\cite{BKI2017} provide the ribosome and polymerase kinetic data used in WAG's Fig.~3(b). For the Hopfield scheme, the gap between our topology-free bound and the least dissipation found (Sec.~\ref{sec:numerics}) measures how loose a topology-independent bound is for this scheme.

\paragraph{Copying, fluctuations and general graphs.} Pigolotti and Sartori~\cite{PigolottiSartori2016} compare copying and proofreading protocols in template-assisted polymerisation; Ouldridge and ten Wolde~\cite{OuldridgeTenWolde2017} show that persistent copies carry costs beyond those of transient discrimination; and Qureshi, Poulton and Ouldridge~\cite{QPO2026} bound the information that templating networks can transmit by a thermodynamic property of the network, finding that networks at the bound have low entropy production and products in a pseudo-equilibrium. That behaviour parallels the zero-net-production instance of Sec.~\ref{sec:ooc}. Here the product is released, not templated.

Thermodynamic uncertainty relations~\cite{BaratoSeifert2015,GHPE2016,HorowitzGingrich2020} constrain current fluctuations; Pi\~neros and Tlusty~\cite{PinerosTlusty2020} apply them to proofreading and show where the uncertainty bound is and is not tight. Owen, Gingrich and Horowitz~\cite{OGH2020} derive universal thermodynamic bounds on the nonequilibrium response of biochemical networks, in which the edge force $F$ enters through $\tanh(F/4)$. Our Hellinger step $T(x,y)\ge4(\sqrt x-\sqrt y)^2$ is, edge by edge, the inequality $F\ge4\tanh(F/4)$ with $F=\ln(x/y)$, because $(\sqrt x-\sqrt y)^2=(x-y)\tanh(F/4)$. Owen and Horowitz~\cite{OwenHorowitz2023} show that the number of states limits the sensitivity of kinetic schemes, Fancher and Horowitz~\cite{FancherHorowitz2026} identify topological building blocks that bound nonequilibrium response, and Liang, De Los Rios and Busiello~\cite{LDB2024} bound steady-state selectivity by the driving affinity, rather than by the entropy production rate.

\c{C}etiner and Gunawardena~\cite{CetinerGunawardena2022} reformulate steady-state probabilities and extend Hopfield's discrimination analysis to general graphs; \c{C}etiner~\cite{Cetiner2026} relates the depth of proofreading to where energy is spent; and Hasegawa~\cite{Hasegawa2026} bounds the error of binary classification from below by the entropy production and the dynamical activity. Hasegawa's bounds involve the activity as well as the entropy production and do not single out the product flux.

\paragraph{Technique.} The Hellinger inequality is textbook~\cite{SasonVerdu2016}, and convex estimates of the same kind underlie variational bounds on entropy production through currents, such as the quadratic current bound~\cite{GHPE2016}. Our Fenchel--Young step is standard; what is new is that it is closed by the exact two-branch identity (TT) and the certificate identity, Eq.~\eqref{eq:master}, which tie the exchange fluxes of the correct branch to the error of the incorrect one. None of the works above bounds the mean dissipation per correct product over all topologies of a class.

\section{Conclusion}\label{sec:concl}
Within WAG's class of kinetic discrimination, lowering the error by a factor $e^{-E}$ below $\eps_0$ costs at least $E+E^2/[2(a-1)]$ in units of $k_BT$ per correct product (and per net product), for every topology in the class. Near equilibrium the least cost per unit of $E$ lies between the proved $\kappa_D$ and $\kappa_2$, and $\kappa_2$ is the optimum over all topologies in linear response. With barrier factors in $[1/a,a]$ it lies between $\kappa_D$ and $\kappa_{\rm s}$, which agree in ratio as $a\to1$ and differ by $O(1/a)$ as $a\to\infty$.

The central open question is the lower side of Conjecture~\ref{conj:lr}: can networks whose small-$E$ limit is not captured by linear response, with conductances that vanish or diverge as $E\to0$, cost less than $\kappa_2$ per unit of $E$, down to $\kappa_D$, a factor $4$ lower for weak discrimination? It is also open whether the saturated ODE solution is the exact optimum for $\Pex$ (Conjecture~\ref{conj:B}). Under non-uniform selective barriers it is open whether the full finite-$E$ envelope of Theorem~\ref{thm:D} (the L, W and B forms plus the mirrored term) extends, and whether Eq.~\eqref{eq:wag21} holds for $E>E^*_D(a)$; under uniform barriers it is open for $1/a\le\mu<\mu_\infty$ and $a>a_c$. For step-specific factors, the exact prefactor threshold above which the unit inequality holds lies between $1/\kappa_2(\bar a)$ and $[1+E_c/(2\bar a-2)]^{-1}$, and it is open whether Corollary~\ref{cor:own} holds without its site conditions once $e^\phi\ge e$ (they are needed at $e^\phi\approx1$).

With internal barrier selectivity in $[1/a,a]$ the near-equilibrium bounds survive for the correct branch and for the total dissipation; for uniform barrier factors $\mu\ge\max(1/a,0.338)$ the WAG inequality holds at every $E$. For step-specific factors it holds with an explicit prefactor and the zero-drive reference $\eps_{\rm b}$, and exact counterexamples mark where no such bound holds, including, for the net-current error, catalytic factors between the barrier factor and the exit's unbinding factor. For the published ribosome and T7 models the step-specific bound is satisfied but trivial or very weak, and whether T7 beats $\eps_{\rm b}$ depends on its poorly constrained unbinding factor $f_{-1}$.

\begin{acknowledgments}
The author used Claude Opus~5.5 (Anthropic) to assist with mathematical exploration and with drafting Python code; the author takes full responsibility for the content of this work.
\end{acknowledgments}

\section*{Data availability}
All code, certificate tables, data and outputs that support the findings of this article are openly available in an archived release (Zenodo, DOI \mbox{10.5281/zenodo.24798360}): scripts with their \mbox{SHA-256} manifest, the certificate tables of Theorem~\ref{thm:B}, stored reference runs and logs, CSV tables, figure scripts, and executed notebooks that reproduce each result at reduced settings. Every table and figure is regenerated with fixed seeds; search values are reproducible as stated next. A complete re-run reproduced every quoted search value of Secs.~\ref{sec:refine}--\ref{sec:selective}; the time-limited searches of Sec.~\ref{sec:ooc} reproduce to the stated digits only, and those of Sec.~\ref{sec:stepspecific} are single runs, archived with their seeds and logs. Derivations, a map from each result to its script, software versions and numerical methods are in the Supplemental Material~\cite{SM}.

\appendix
\section{Saturated ODE}\label{app:ode}
With $y=H/b$ and tangent parameter $t$, saturating DUAL gives
\begin{align*}
F+y&=\hat\alpha(t),\\
(\hat\alpha(t)-y)(a-u)/(bu)+y&=\hat f(t),\\
y'&=(\hat\alpha(t)-y)/(bu).
\end{align*}
At $u=1$ there is a Briot--Bouquet singular point. Near it, with $\zeta=1-u$, $F=c\zeta+\tfrac{a(a+1)^2}{3b^3}\zeta^3+O(\zeta^4)$. For $u\to0$, $F\propto u^{-1/b}$.

\section{Notation}\label{app:notation}
Table~\ref{tab:notation} collects the symbols used in the main text.
\begin{widetext}
\captionof{table}{Symbols.}
\label{tab:notation}
\footnotesize
\begin{ruledtabular}
\begin{tabular}{llll}
symbol & meaning & symbol & meaning\\
\hline
\makecell[tl]{$a=e^\Delta$, $b=a-1$,\\ $c=4a/b$} & \makecell[tl]{discrimination factor (WAG's $x$);\\ shorthands} & \makecell[tl]{$\Upsilon_a(E)$, $g$} & \makecell[tl]{certified bound of Theorem~\ref{thm:B}; saturated\\ ODE solution (Appendix~\ref{app:ode})}\\
\makecell[tl]{$k_0$, $W$} & \makecell[tl]{exit unbinding rate (WAG's $a$);\\ product-release rate} & \makecell[tl]{$\vartheta_k$, $M$} & \makecell[tl]{certificate slopes (Lemma~\ref{lem:pl}); recovery-chain\\ length}\\
\makecell[tl]{$k_{i\to j}$, $l_i$, $K_{ij}$} & \makecell[tl]{edge labels; return rates; internal rates} & \makecell[tl]{$\mathcal G_a(E)$, $\mathcal G^{\lambda_0}_a(E)$, $E^*_D$} & \makecell[tl]{single-exit networks at given $a$ and $E$, of\\ the class and with barrier factors in $[\lambda_0,a]$\\ (Theorem~\ref{thm:R}); root of $\kappa_D(1-e^{-E})=E$}\\
\makecell[tl]{$n$, $s$} & \makecell[tl]{exit site; feeder site (two-site families)} & \makecell[tl]{$r_s$, $l_s$, $k_t=\tau l_s$, $\delta$} & \makecell[tl]{feeder injection and unbinding rate,\\ transfer rate and excess parameter of the\\ sharpness family (Remark~\ref{rem:Asharp})}\\
\makecell[tl]{$p_i$, $q_i$, $u_i=aq_i/p_i$} & \makecell[tl]{correct/incorrect occupations and their\\ ratio} & \makecell[tl]{$\kappa_D$, $\kappa_2$, $\kappa_{\rm s}$, $\kappa(a,t)$} & \makecell[tl]{proved total-$P$ constant; linear-response\\ optimum in the class and with barrier\\ factors in $[1/a,a]$; its two-site formula,\\ $t=\lambda/a$ (Theorem~\ref{thm:R})}\\
\makecell[tl]{$r_i$, $U_i$, $J_i$, $X_i$} & \makecell[tl]{injection, return (unbinding), product and\\ total exit fluxes, correct branch} & \makecell[tl]{$\nu_{\rm ex}$, $\nu_{\rm in}$, $\nu_e$; $\tilde b=b/a$} & \makecell[tl]{equilibrium exchange and internal fluxes\\ (conductances) in linear response\\ (Sec.~\ref{sec:lr}); shorthand}\\
\makecell[tl]{$\sigma=J$, $\eps$, $\eps_0=1/a$,\\ $\eps_c$} & \makecell[tl]{speed, error, WAG's reference,\\ closed-system error} & \makecell[tl]{$\lambda_{ij}$, $\mathcal D$, $\tilde c=c/b$} & \makecell[tl]{barrier factors; $\sum_iJ_i(1-u_i)_+$; shorthand\\ in the proof of Theorem~\ref{thm:S}}\\
\makecell[tl]{$E=\ln(\eps_0/\eps)$,\\ $\Delta=\ln a$} & \makecell[tl]{excess and intrinsic discrimination} & \makecell[tl]{$\varrho=e^{\upsilon}$, $Q$, $V$} & \makecell[tl]{$u_j/u_i$ and the edge quadratic (proof of\\ Theorem~\ref{thm:S}); $c(1-e^{-E})-E$ (Corollary~\ref{cor:sel})}\\
\makecell[tl]{$T(x,y)$, $f$, $f^*$, $\varpi$} & \makecell[tl]{Schnakenberg term, its generator, convex\\ conjugate, Lambert function} & \makecell[tl]{$\mu$, $a_\mu=a/\mu$} & \makecell[tl]{uniform barrier factor; image\\ discrimination factor (Proposition~\ref{prop:uniform})}\\
\makecell[tl]{$\Pex$, $\Pex^D$, $P^C_{\rm int}$, $P^D_{\rm int}$,\\ $P$} & \makecell[tl]{exchange and internal (two branches), total\\ entropy production} & \makecell[tl]{$\gamma_i$, $a_i$, $\lambda_{ij}$, $\omega$} & \makecell[tl]{step-specific on, return, internal and\\ catalytic factors, Eq.~(\ref{eq:G1})}\\
\makecell[tl]{$F$, $H$, $\alpha_i$, $R_i$, $C_{ji}$} & \makecell[tl]{certificate pair and the terms of\\ Proposition~\ref{prop:master}} & \makecell[tl]{$\psi_i$, $a'_i$, $\omega'$; $\bar a$, $a''$, $\Gamma$,\\ $\bar E$, $\bar E^*$} & \makecell[tl]{gauge and gauged factors; effective factor,\\ exit factor, prefactor and excess of\\ Theorem~\ref{thm:G}; largest admissible $\bar E$}\\
\makecell[tl]{(KL), (TT)} & \makecell[tl]{identities of Lemma~\ref{lem:id}; Eqs.~(\ref{eq:R})--(\ref{eq:W}) are the\\ branch balances} & \makecell[tl]{$\phi_i$, $\eps_{\rm b}$, $E_{\rm b}$} & \makecell[tl]{energy shifts; zero-drive reference error and\\ excess, Eq.~(\ref{eq:epseq})}\\
\makecell[tl]{$\ell=(-\ln u)_+$,\\ $\ell_i=\ell(u_i)$} & \makecell[tl]{excess per site (Theorem~\ref{thm:L})} & \makecell[tl]{$\theta=e^{-A_p}$, $P_{\rm res}$,\\ $\sigma_{\rm net}=(1-\theta)\sigma$} & \makecell[tl]{rebinding fraction of product release ($A_p$ its\\ affinity); resolved entropy production; net\\ product flux}\\
\makecell[tl]{$\hat\alpha(t)$, $\hat f(t)$} & \makecell[tl]{parametrisation of $f^*$, $f^*(\hat\alpha(t))=\hat f(t)$} & \makecell[tl]{$C$, $D$ (as labels)} & \makecell[tl]{correct and incorrect branches}\\
\makecell[tl]{$\mathcal K$, $\Psi(E)=\mathcal K(e^{-E})$} & \makecell[tl]{certificate of Theorem~\ref{thm:W}} &  & \\
\end{tabular}
\end{ruledtabular}
\end{widetext}


\vspace*{180pt}
\begin{thebibliography}{99}
\bibitem{Hopfield1974} J. J. Hopfield, Kinetic proofreading: A new mechanism for reducing errors in biosynthetic processes requiring high specificity, Proc.\ Natl.\ Acad.\ Sci.\ USA \textbf{71}, 4135 (1974).
\bibitem{Ninio1975} J. Ninio, Kinetic amplification of enzyme discrimination, Biochimie \textbf{57}, 587 (1975).
\bibitem{Boeger2022} H. Boeger, Kinetic proofreading, Annu.\ Rev.\ Biochem.\ \textbf{91}, 423 (2022).
\bibitem{Bennett1979} C. H. Bennett, Dissipation-error tradeoff in proofreading, BioSystems \textbf{11}, 85 (1979).
\bibitem{EhrenbergBlomberg1980} M. Ehrenberg and C. Blomberg, Thermodynamic constraints on kinetic proofreading in biosynthetic pathways, Biophys.\ J.\ \textbf{31}, 333 (1980).
\bibitem{YKI2022} Q. Yu, A. B. Kolomeisky, and O. A. Igoshin, The energy cost and optimal design of networks for biological discrimination, J.\ R.\ Soc.\ Interface \textbf{19}, 20210883 (2022).
\bibitem{MKI2019} J. D. Mallory, A. B. Kolomeisky, and O. A. Igoshin, Trade-offs between error, speed, noise, and energy dissipation in biological processes with proofreading, J.\ Phys.\ Chem.\ B \textbf{123}, 4718 (2019).
\bibitem{MuruganHuseLeibler2012} A. Murugan, D. A. Huse, and S. Leibler, Speed, dissipation, and error in kinetic proofreading, Proc.\ Natl.\ Acad.\ Sci.\ USA \textbf{109}, 12034 (2012).
\bibitem{MuruganHuseLeibler2014} A. Murugan, D. A. Huse, and S. Leibler, Discriminatory proofreading regimes in nonequilibrium systems, Phys.\ Rev.\ X \textbf{4}, 021016 (2014).
\bibitem{SartoriPigolotti2015} P. Sartori and S. Pigolotti, Thermodynamics of error correction, Phys.\ Rev.\ X \textbf{5}, 041039 (2015).
\bibitem{PigolottiSartori2016} S. Pigolotti and P. Sartori, Protocols for copying and proofreading in template-assisted polymerization, J.\ Stat.\ Phys.\ \textbf{162}, 1167 (2016).
\bibitem{OuldridgeTenWolde2017} T. E. Ouldridge and P. R. ten Wolde, Fundamental costs in the production and destruction of persistent polymer copies, Phys.\ Rev.\ Lett.\ \textbf{118}, 158103 (2017).
\bibitem{WAG2018} F. Wong, A. Amir, and J. Gunawardena, Energy-speed-accuracy relation in complex networks for biological discrimination, Phys.\ Rev.\ E \textbf{98}, 012420 (2018); arXiv:1710.06038.
\bibitem{BKI2017} K. Banerjee, A. B. Kolomeisky, and O. A. Igoshin, Elucidating interplay of speed and accuracy in biological error correction, Proc.\ Natl.\ Acad.\ Sci.\ USA \textbf{114}, 5183 (2017).
\bibitem{SartoriPigolotti2013} P. Sartori and S. Pigolotti, Kinetic versus energetic discrimination in biological copying, Phys.\ Rev.\ Lett.\ \textbf{110}, 188101 (2013).
\bibitem{SM} See Supplemental Material for step-by-step derivations of all results, the sharpness constructions, the two-site selectivity bound and the numerical methods.
\bibitem{Schnakenberg1976} J. Schnakenberg, Network theory of microscopic and macroscopic behavior of master equation systems, Rev.\ Mod.\ Phys.\ \textbf{48}, 571 (1976).
\bibitem{PinerosTlusty2020} W. D. Pi\~neros and T. Tlusty, Kinetic proofreading and the limits of thermodynamic uncertainty, Phys.\ Rev.\ E \textbf{101}, 022415 (2020).
\bibitem{BerxProesmans2024EPL} J. Berx and K. Proesmans, Universal thermodynamic bounds on the Fano factor of discriminatory networks with unidirectional transitions, Europhys.\ Lett.\ \textbf{145}, 51001 (2024); arXiv:2312.01051.
\bibitem{KBG2022} P. Kumar, K. Banerjee, and G. Gangopadhyay, Interplay of energy, dissipation, and error in kinetic proofreading: Control via concentration and binding energy, Physica A \textbf{603}, 127735 (2022).
\bibitem{CMP2023} D. Chiuchi\`u, S. Mondal, and S. Pigolotti, Pareto optimal fronts of kinetic proofreading, New J.\ Phys.\ \textbf{25}, 043007 (2023); arXiv:2208.09381.
\bibitem{BerxProesmans2024JRSI} J. Berx and K. Proesmans, Trade-offs and thermodynamics of energy-relay proofreading, J.\ R.\ Soc.\ Interface \textbf{21}, 20240232 (2024); arXiv:2403.07626.
\bibitem{CuiMehta2018} W. Cui and P. Mehta, Identifying feasible operating regimes for early T-cell recognition: The speed, energy, accuracy trade-off in kinetic proofreading and adaptive sorting, PLoS ONE \textbf{13}, e0202331 (2018).
\bibitem{RaoPeliti2015} R. Rao and L. Peliti, Thermodynamics of accuracy in kinetic proofreading: Dissipation and efficiency trade-offs, J.\ Stat.\ Mech.\ (2015) P06001; arXiv:1504.02494.
\bibitem{QPO2026} B. Qureshi, J. M. Poulton, and T. E. Ouldridge, Thermodynamic limits in far-from-equilibrium molecular templating networks, Newton \textbf{2}, 100302 (2026), doi:10.1016/j.newton.2025.100302; arXiv:2404.02791.
\bibitem{BaratoSeifert2015} A. C. Barato and U. Seifert, Thermodynamic uncertainty relation for biomolecular processes, Phys.\ Rev.\ Lett.\ \textbf{114}, 158101 (2015).
\bibitem{GHPE2016} T. R. Gingrich, J. M. Horowitz, N. Perunov, and J. L. England, Dissipation bounds all steady-state current fluctuations, Phys.\ Rev.\ Lett.\ \textbf{116}, 120601 (2016).
\bibitem{HorowitzGingrich2020} J. M. Horowitz and T. R. Gingrich, Thermodynamic uncertainty relations constrain non-equilibrium fluctuations, Nat.\ Phys.\ \textbf{16}, 15 (2020).
\bibitem{OGH2020} J. A. Owen, T. R. Gingrich, and J. M. Horowitz, Universal thermodynamic bounds on nonequilibrium response with biochemical applications, Phys.\ Rev.\ X \textbf{10}, 011066 (2020).
\bibitem{OwenHorowitz2023} J. A. Owen and J. M. Horowitz, Size limits the sensitivity of kinetic schemes, Nat.\ Commun.\ \textbf{14}, 1280 (2023).
\bibitem{FancherHorowitz2026} S. Fancher and J. M. Horowitz, Topological building blocks of nonequilibrium response, arXiv:2607.12096 (2026).
\bibitem{LDB2024} S. Liang, P. De Los Rios, and D. M. Busiello, Thermodynamic bounds on symmetry breaking in linear and catalytic biochemical systems, Phys.\ Rev.\ Lett.\ \textbf{132}, 228402 (2024); arXiv:2212.12074.
\bibitem{CetinerGunawardena2022} U. \c{C}etiner and J. Gunawardena, Reformulating nonequilibrium steady states and generalized Hopfield discrimination, Phys.\ Rev.\ E \textbf{106}, 064128 (2022).
\bibitem{Cetiner2026} U. \c{C}etiner, Where energy is spent sets the depth of kinetic proofreading, arXiv:2608.25748 (2026).
\bibitem{Hasegawa2026} Y. Hasegawa, Thermodynamics of classifiers,\newline arXiv:2605.24365 (2026).
\bibitem{SasonVerdu2016} I. Sason and S. Verd\'u, $f$-divergence inequalities, IEEE Trans.\ Inf.\ Theory \textbf{62}, 5973 (2016).
\end{thebibliography}
\end{document}